\documentclass[twocolumn,aps,pra,notitlepage,superscriptaddress,longbibliography]{revtex4-1}
\usepackage[table,dvipsnames]{xcolor}
\usepackage{amsmath,amssymb,amsthm,mathtools,mathrsfs}
\usepackage{tikz}
\usepackage{adjustbox}
\usepackage{dsfont}
\usepackage[normalem]{ulem}
\usepackage{enumerate}
\usepackage{physics}
\usepackage[colorlinks, linkcolor = ForestGreen, anchorcolor = blue, citecolor = violet, urlcolor = violet]{hyperref}

\theoremstyle{plain}
\newtheorem{theorem}{Theorem}
\newtheorem{lemma}{Lemma}
\newtheorem{proposition}{Proposition}
\newtheorem{corollary}{Corollary}
\theoremstyle{definition}
\newtheorem{definition}{Definition}
\newtheorem{remarkx}{Remark}
\newenvironment{remark}
  {\pushQED{\qed}\remarkx}
  {\popQED\endremarkx}

\newtheorem{examplex}{Example}
\newenvironment{example}
  {\pushQED{\qed}\examplex}
  {\popQED\endexamplex}

\newcommand{\bd}{\begin{definition}}
\newcommand{\ed}{\end{definition}}
\newcommand{\bt}{\begin{theorem}}
\newcommand{\et}{\end{theorem}}
\newcommand{\bn}{\begin{proposition}}
\newcommand{\en}{\end{proposition}}
\newcommand{\be}{\begin{equation}}
\newcommand{\ee}{\end{equation}}
\newcommand{\blem}{\begin{lemma}}
\newcommand{\elem}{\end{lemma}}
\newcommand{\bx}{\begin{example}}
\newcommand{\ex}{\end{example}}
\newcommand{\bprf}{\begin{proof}}
\newcommand{\eprf}{\end{proof}}

\DeclareMathAlphabet{\mathpzc}{OT1}{pzc}{m}{it} 
 \DeclareFontFamily{OT1}{pzc}{}
 \DeclareFontShape{OT1}{pzc}{m}{it}{ <-> s*[1.2] pzcmi7t }{}
 \DeclareMathAlphabet{\mathpzc}{OT1}{pzc}{m}{it}
 
\def\C{{{\mathbb C}}}
\newcommand{\id}{\operatorname{id}}
\newcommand{\CPTP}{\mathrm{CPTP}}
\newcommand{\Choi}{\mathscr{C}}

\def\E{\mathcal{E}}
\def\H{\mathcal{H}}
\def\F{\mathcal{F}}
\def\L{\mathcal{L}}

\def\J{\mathscr{J}}
\def\C{\mathbb{C}}

\def\S{\mathfrak{S}}
\def\D{\mathfrak{D}}

\begin{document}									

\title{Synchronistic quantum correlations}

\author{James Fullwood}
\email{fullwood@hainanu.edu.cn}
\affiliation{School of Mathematics and Statistics, Hainan University, Haikou, Hainan Province, 570228, China}
\affiliation{Hainan International Exchange Center for Theoretical Physics, Haikou, Hainan Province, 570228, China}
\author{Weixiang Ye}
\email{wxy@hainanu.edu.cn}
\affiliation{Hainan International Exchange Center for Theoretical Physics, Haikou, Hainan Province, 570228, China}
\affiliation{Center for Theoretical Physics, School of Physics and Optoelectronic Engineering, Hainan University, Haikou, Hainan Province, 570228, China}

\date{\today}

\begin{abstract}
Building on the notion of synchronized dynamics introduced by Lie and Kwon for interferometric probes of open quantum systems, we investigate how synchronistic effects manifest in sequential measurements of non-interacting systems running in parallel. In doing so, we uncover a new class of \emph{synchronistic correlations} that may be viewed as a spatiotemporal form of entanglement. For non-interacting multi-qubit systems, we show that these correlations are activated by coarse-grained global parity measurements that extract only the product of multi-spin outcomes rather than resolving each spin individually. By extracting less information, such probes couple the parallel systems without any direct interaction and can be implemented via a single ancillary qubit. As a result, sequential global parity measurements can yield perfect correlation even when local sequential spin measurements produce pure white noise. Exploiting this local-to-global disparity, we construct a protocol that hides a classical bit from all local sequential Pauli measurements on a single qubit while allowing deterministic single-shot decoding via a synchronized reference qubit. We further prove that a dynamics cannot exhibit synchronistic correlations, a property we term \emph{semi-classicality}, if and only if its channel is compatible with the initial state's spectral measurement. Operationally, we show that every non-semi-classical qubit dynamics yields an advantage in a reference-assisted retrodiction game and can be certified from finite samples using nine global parity correlators. Finally, we apply these results to sequential tests of quantum contextuality, clarifying the foundational role of the L\"uders update rule in sustaining state-independent violations of noncontextuality.
\end{abstract}

\maketitle
	
Quantum entanglement reveals that local randomness can be a byproduct of perfect nonlocal correlation~\cite{EPR,Schrodinger_1935,Bell64}. Over the past several decades, this interplay between the local and global properties of entangled states has emerged as a fundamental resource in quantum information processing and quantum computing~\cite{Horodecki_2009,NiCh11}. In particular, tasks such as superdense coding~\cite{Bennett_1992} and quantum error correction~\cite{Shor_1995,Steane_1996,Knill_1997} exploit the capacity of composite systems to encode information in global correlations while revealing nothing to probes of individual subsystems, enabling information-processing capabilities that have no classical counterpart.

In Ref.~\cite{Lie_2025}, Lie and Kwon identified a new type of quantum correlation termed \emph{quantum synchronization}, which may be viewed as a correlation between dynamics rather than between systems. While their analysis focused on interferometric probes of quantum dynamics, here we investigate the effects of synchronization on sequential measurements of non-interacting systems. In particular, we show that if two initially uncorrelated qubits undergo synchronized dynamics in parallel, then local sequential spin measurements on each qubit can yield white noise, while the corresponding sequential global parity measurements on both qubits can be perfectly correlated---an effect that we show cannot occur when the dynamics are unsynchronized.

This disparity between local and global correlations may thus be viewed as a spatiotemporal form of entanglement~\cite{BTCV04}, and we show that such `synchronistic correlations' can be utilized as a communication resource. Specifically, we construct a protocol in which Alice encodes a classical bit into an ensemble of qubit dynamics on a system $A$ such that no local sequential Pauli measurement on $A$ yields any information about the encoded bit. By pairing $A$ with a reference qubit $B$ evolving independently under a fixed, suitably chosen dynamics synchronized with Alice's, a global observer Charlie can nevertheless decode the bit deterministically in a single run by performing a coarse-grained global parity measurement on $AB$ at the initial time---revealing only the product of the two spin outcomes without resolving either spin individually---and subsequently measuring the two spins separately. Moreover, we show that the initial parity measurement cannot be performed with independent local apparatuses, and we give an explicit ancilla-mediated L\"uders circuit~\cite{Lu06} that extracts the joint parity while preserving the coherences on which these synchronistic correlations depend.

Although quantum synchronization was originally defined within the theory of spacetime quantum states~\cite{FJV15,HHPBS17,FuPa22,LiNg23,LJQLD24}, we show here that synchronization of a pair of quantum dynamics represented by state-channel pairs $(\rho,\E)$ and $(\sigma,\F)$ is completely characterized by the non-vanishing of both commutators $[\rho\otimes\mathds{1},\J(\E)]$ and $[\sigma\otimes\mathds{1},\J(\F)]$, where $\J(\E)$ and $\J(\F)$ denote the Jamio{\l}kowski operators~\cite{Ja72} of the respective channels (which differ from their Choi matrices~\cite{Ch75} by a partial transpose). Physically, the vanishing of $[\rho\otimes\mathds{1},\J(\E)]$ is a necessary condition for $(\rho,\E)$ to admit a classical stochastic representation, and we refer to dynamics satisfying this condition as \emph{semi-classical}. We establish an operational characterization of semi-classicality in terms of measurement--channel compatibility~\cite{Heinosaari_2013,Heinosaari_2017,GPS21,BKMPT23,Guhne_2023}, proving that $[\rho\otimes\mathds{1},\J(\E)]=0$ holds if and only if the spectral measurement of $\rho$ is compatible with $\E$, meaning that a single physical process can jointly realize $\E$ and record the outcomes of that measurement on an auxiliary register.

Taken together, these results suggest a resource-theoretic interpretation of quantum dynamics~\cite{CFS16,Chitambar_2019,Gour_2019} in which state-channel pairs $(\rho,\E)$ serve as the objects of interest, with semi-classical dynamics playing the role of free objects analogous to separable states in entanglement theory~\cite{We89}. We ground this perspective operationally by utilizing our communication protocol to formulate a reference-assisted retrodiction game in which the reference qubit $B$ undergoes a known dynamics $(\sigma,\F)$ and Charlie attempts to guess Alice's hidden bit via a sequential global parity measurement. For the nine pairs of Pauli measurements in this game, we prove that $(\sigma,\F)$ yields a non-trivial decoding advantage over random guessing if and only if $[\sigma\otimes\mathds{1},\J(\F)]\neq 0$, establishing every non-semi-classical qubit dynamics as operationally resourceful. When $(\sigma,\F)$ is instead treated as an unknown black box, pairing it in parallel with an auxiliary qubit undergoing a known non-semi-classical dynamics allows both the commutator $[\sigma\otimes\mathds{1},\J(\F)]$ and its Hilbert--Schmidt norm to be reconstructed from nine sequential global parity correlators, yielding a finite-sample certification of non-semi-classicality without full process tomography~\cite{Chuang_1997,Poyatos_1997}. 

Finally, we apply our framework to sequential tests of quantum contextuality~\cite{Kochen_1967,Budroni2022}, focusing on the Peres--Mermin (PM) square~\cite{Peres_1990,Mermin_1990,Mermin_1993} and the associated Cabello inequality~\cite{Cabello_2008}. On uncorrelated product inputs, we show that the initial two-time correlations in the global parity contexts of the PM square are purely synchronistic, elucidating the foundational role of the coarse-grained L\"uders update rule in preserving inter-system coherence and sustaining violations of the Cabello inequality. Crucially, whereas standard analyses of sequential contextuality assume noiseless identity evolution between measurements, our approach naturally incorporates open-system dynamics acting between consecutive measurements, which is essential for experimental realizations. Analyzing parallel dephasing and depolarizing channels, we derive both qualitative no-go conditions and sharp thresholds governed by the state--channel commutator for exceeding the ideal Cabello bound, establishing the intermediate quantum dynamics itself as a quantifiable resource in sequential contextuality.

\section{Preliminaries}\label{sec:preliminaries}

Given a quantum system $A$ with finite-dimensional Hilbert space $\H_A$ of dimension $d_A$, we let $\L(\H_A)$ denote the algebra of linear operators on $\H_A$, with $\mathds{1}_A \in \L(\H_A)$ denoting the identity operator. The set of density operators on $\H_A$ will be denoted by $\S(A) \subset \L(\H_A)$, which will be identified with the state space of $A$. Given a pair of finite-dimensional systems $A$ and $A'$, a linear map $\E:\L(\H_A)\to \L(\H_{A'})$ which is completely positive and trace-preserving will be referred to as a \emph{quantum channel} from $A$ to $A'$, and the set of all quantum channels from $A$ to $A'$ will be denoted by $\CPTP(A,A')$. A state-channel pair $(\rho,\E)$ with $\rho\in \S(A)$ and $\E\in \CPTP(A,A')$ will be referred to as a \emph{quantum dynamics} from $A$ to $A'$, and the set of all quantum dynamics from $A$ to $A'$ will be denoted by $\D(A,A')$. 

For any linear map $\E : \mathcal{L}(\H_A) \to \mathcal{L}(\H_{A'})$, the \emph{Jamio{\l}kowski operator} associated with $\E$ is the bipartite operator $\J(\E) \in \mathcal{L}(\H_A \otimes \H_{A'})$ given by~\cite{Ja72}
\[
\J(\E) = (\id_A \otimes\, \E)({\tt SWAP}) = \sum_{i,j=1}^{d_A} \dyad{i}{j} \otimes \E(\dyad{j}{i}) \, ,
\]
where ${\tt SWAP} \in \mathcal{L}(\H_A \otimes \H_A)$ is the swap operator on two copies of $A$ and $\{\ket{i}\}_{i=1}^{d_A}$ is any orthonormal basis of $\H_A$. Relative to a fixed orthonormal basis, $\J(\E)$ is obtained from the Choi matrix $\Choi(\E) = \sum_{i,j} \dyad{i}{j} \otimes \E(\dyad{i}{j})$~\cite{Ch75} by partial transposition on $A$. While the Choi matrix is a basis-dependent construction, the Jamio\l kowski operator is a basis-independent construction which will be crucial for our analysis. Moreover, when $\E \in \CPTP(A,A')$, the Choi matrix $\Choi(\E)$ is positive semidefinite, whereas the Jamio\l kowski operator $\J(\E)$ is a Hermitian operator satisfying $\mathrm{Tr}_{A'}[\J(\E)] = \mathds{1}_A$ that is not positive semidefinite in general. The action of any linear map $\E : \mathcal{L}(\H_A) \to \mathcal{L}(\H_{A'})$ on an operator $X \in \mathcal{L}(\H_A)$ is then recovered from $\J(\E)$ via
\begin{align}
\E(X) &= \mathrm{Tr}_A\bigl[(X \otimes \mathds{1}_{A'})\,\J(\E)\bigr] \nonumber \\
      &= \mathrm{Tr}_A\bigl[\J(\E)\,(X \otimes \mathds{1}_{A'})\bigr] \, . \label{eq:channel-action}
\end{align}

In this work, we consider two pairs $(A,A')$ and $(B,B')$ of finite-dimensional quantum systems endowed with dynamics $(\rho,\E)\in \D(A,A')$ and $(\sigma,\F)\in \D(B,B')$. In such a case, the dynamics $(\rho\otimes \sigma,\E\otimes \F)\in \D(AB,A'B')$ will be referred to as the \emph{parallel dynamics} associated with $(\rho,\E)$ and $(\sigma,\F)$. The Jamio{\l}kowski operator of the parallel channel $\E\otimes \F$ factorizes up to subsystem reordering. Specifically, letting $W : \H_A \otimes \H_B \otimes \H_{A'} \otimes \H_{B'} \to \H_A \otimes \H_{A'} \otimes \H_B \otimes \H_{B'}$ be the canonical unitary swap defined on product vectors by
\begin{equation}\label{eq:canonical-swap}
W\bigl(\ket{a}\ket{b}\ket{a'}\ket{b'}\bigr) = \ket{a}\ket{a'}\ket{b}\ket{b'} \, ,
\end{equation}
we have
\begin{equation}\label{eq:jamiolkowski-factor}
W\,\J(\E \otimes \F)\,W^\dagger = \J(\E) \otimes \J(\F) \, .
\end{equation}

To formulate quantum synchronization and analyze the correlations arising from parallel dynamics, we now introduce spacetime quantum states~\cite{FJV15,HHPBS17,ZPTGVF18,FuPa22,LiNg23,FuPa24,Lie_Fu_2025,Guo_2025,Diaz_2026,Fullwood_2026,Lie_2026}, which will play a central role throughout this work.

\bd\label{def:sot}
The \emph{spacetime state} associated with a quantum dynamics $(\rho,\E) \in \D(A,A')$ is the operator $\psi(\rho,\E) \in \mathcal{L}(\H_A \otimes \H_{A'})$ given by
\[
\psi(\rho,\E) = (\rho \otimes \mathds{1}_{A'})\,\J(\E) \, .
\]
The Hermitian and anti-Hermitian parts of $\psi(\rho,\E)$ are given respectively by
\begin{align}
\psi_H(\rho,\E) &= \frac{1}{2}\bigl(\psi(\rho,\E) + \psi(\rho,\E)^{\dag}\bigr) \, , \label{eq:pdo} \\
\psi_{\bar{H}}(\rho,\E) &= \frac{1}{2}\bigl(\psi(\rho,\E) - \psi(\rho,\E)^{\dag}\bigr) \, . \label{eq:anti-herm-part}
\end{align}
The Hermitian part $\psi_H(\rho,\E)$ will be referred to as the \emph{pseudo-density operator} associated with $(\rho,\E)$.
\ed

Encoding a quantum dynamics as a bipartite operator places spatial and temporal correlations on an equal footing, extending density-matrix methods from spacelike to genuine spatiotemporal scenarios. Within this representation, negative eigenvalues of $\psi_H(\rho,\E)$ and the non-Hermiticity of $\psi(\rho,\E)$ act as direct witnesses of causal influence and non-classical temporal correlations, while trace pairings with product observables recover sequential measurement statistics and Kirkwood--Dirac quasiprobabilities~\cite{Lostaglio_2023,FuPa24,Guo_2025,FuWu_2026,JMK_2026,Jia_Xiao_2026}. In the study of quantum dynamics, this spacetime formalism has led to new insights in quantum causal inference~\cite{song23,Liu_2024,Liu_2025,Song_2025,Tolotti_2026,FullwoodYe_2026}, quantum Bayes' rules and virtual broadcasting~\cite{FuPa22a,PFBC23}, quantum optimal transport~\cite{Hoogsteder_Riera_2026}, and dynamical information measures such as quantum mutual information in time and quantum information loss~\cite{FuPa23,Wu_2025,FuGuo_2026}.

By Eq.~\eqref{eq:channel-action} and the identity $\mathrm{Tr}_{A'}[\J(\E)] = \mathds{1}_A$, both $\psi(\rho,\E)$ and $\psi_H(\rho,\E)$ have unit trace and satisfy the marginal conditions $\mathrm{Tr}_{A'}[\psi(\rho,\E)] = \mathrm{Tr}_{A'}[\psi_H(\rho,\E)] = \rho$ and $\mathrm{Tr}_A[\psi(\rho,\E)] = \mathrm{Tr}_A[\psi_H(\rho,\E)] = \E(\rho)$, whereas $\psi_{\bar{H}}(\rho,\E)$ has vanishing marginals on both $A$ and $A'$. Since $\rho \otimes \mathds{1}_{A'}$ and $\J(\E)$ are Hermitian, we have
\[
\psi(\rho,\E)^{\dag} = \J(\E)(\rho \otimes \mathds{1}_{A'}) \, ,
\]
so that
\begin{align}
\psi_H(\rho,\E) &= \frac{1}{2}\bigl\{\rho \otimes \mathds{1}_{A'},\,\J(\E)\bigr\} \, , \nonumber \\
\psi_{\bar{H}}(\rho,\E) &= \frac{1}{2}\bigl[\rho \otimes \mathds{1}_{A'},\,\J(\E)\bigr] \, . \label{eq:ah-comm}
\end{align}
Decomposing $\psi(\rho,\E)$ into its Hermitian and anti-Hermitian parts therefore yields
\begin{equation}\label{eq:hermitian-decomp}
\psi(\rho,\E) = \psi_H(\rho,\E) + \psi_{\bar{H}}(\rho,\E) \, .
\end{equation}
In particular, $\psi(\rho,\E)$ is Hermitian---equivalently, $\psi(\rho,\E) = \psi_H(\rho,\E)$---if and only if $[\rho \otimes \mathds{1}_{A'},\,\J(\E)] = 0$. In the multi-qubit setting, $\psi_H(\rho,\E)$ coincides with the bipartite pseudo-density matrix of Ref.~\cite{FJV15} (see Refs.~\cite{Fu23,FuPa24}), which directly encodes two-time Pauli expectation values.

Finally, combining Eq.~\eqref{eq:jamiolkowski-factor} with the identity 
\[
W\bigl((\rho\otimes\sigma)\otimes\mathds{1}_{A'B'}\bigr)W^{\dag} = (\rho\otimes\mathds{1}_{A'})\otimes(\sigma\otimes\mathds{1}_{B'})
\]
shows that the spacetime state factorizes under parallel composition of independent dynamics. In particular, for all $(\rho,\E) \in \D(A,A')$ and $(\sigma,\F) \in \D(B,B')$,
\begin{equation}\label{eq:spacetime-factor}
W\,\psi(\rho \otimes \sigma,\,\E \otimes \F)\,W^{\dag} = \psi(\rho,\E) \otimes \psi(\sigma,\F) \, ,
\end{equation}
and taking Hermitian adjoints yields the same factorization for $\psi(\rho,\E)^{\dag}$. 

While Eq.~\eqref{eq:spacetime-factor} shows that the spacetime state $\psi(\rho,\E)$ always factorizes under parallel composition of independent dynamics, its Hermitian part $\psi_H(\rho,\E)$ does not share this property in general. Following Ref.~\cite{Lie_2025}, this lack of factorization for the pseudo-density operator motivates the following definition of quantum synchronization.

\bd\label{def:sync}
Two quantum dynamics $(\rho,\E) \in \D(A,A')$ and $(\sigma,\F) \in \D(B,B')$ are said to be \emph{unsynchronized} if
\begin{equation}\label{eq:unsync-def}
W\,\psi_H(\rho \otimes \sigma,\,\E \otimes \F)\,W^{\dag} = \psi_H(\rho,\E) \otimes \psi_H(\sigma,\F) \, ,
\end{equation}
where $W$ is the canonical swap of Eq.~\eqref{eq:canonical-swap}. Otherwise, $(\rho,\E)$ and $(\sigma,\F)$ are said to be \emph{synchronized}.
\ed

The Hermitian decomposition of a spacetime state in Eq.~\eqref{eq:hermitian-decomp} yields an exact algebraic formula for the obstruction to Eq.~\eqref{eq:unsync-def}, which we now use to characterize synchronization directly in terms of the commutators $[\rho\, \otimes \mathds{1}_{A'},\,\J(\E)]$ and $[\sigma \otimes \mathds{1}_{B'},\,\J(\F)]$.

\bt\label{thm:sync-commutator}
For any two quantum dynamics $(\rho,\E) \in \D(A,A')$ and $(\sigma,\F) \in \D(B,B')$, the parallel pseudo-density operator satisfies
\begin{equation}\label{eq:pdo-parallel-decomp}
\begin{split}
&W\,\psi_H(\rho \otimes \sigma,\,\E \otimes \F)\,W^{\dag} \\
&\quad = \psi_H(\rho,\E) \otimes \psi_H(\sigma,\F) \\
&\qquad + \frac{1}{4}\bigl[\rho \otimes \mathds{1}_{A'},\,\J(\E)\bigr] \otimes \bigl[\sigma \otimes \mathds{1}_{B'},\,\J(\F)\bigr] \, .
\end{split}
\end{equation}
Consequently, $(\rho,\E)$ and $(\sigma,\F)$ are synchronized if and only if both $[\rho \otimes \mathds{1}_{A'},\,\J(\E)] \neq 0$ and $[\sigma \otimes \mathds{1}_{B'},\,\J(\F)] \neq 0$.
\et

\bprf
By Eqs.~\eqref{eq:pdo}, \eqref{eq:anti-herm-part}, and \eqref{eq:hermitian-decomp}, we have $\psi(\rho,\E) = \psi_H(\rho,\E) + \psi_{\bar{H}}(\rho,\E)$ and $\psi(\rho,\E)^{\dag} = \psi_H(\rho,\E) - \psi_{\bar{H}}(\rho,\E)$. Applying the parallel factorization identity~\eqref{eq:spacetime-factor} together with its Hermitian adjoint yields
\begin{align*}
&W\,\psi_H(\rho \otimes \sigma,\,\E \otimes \F)\,W^{\dag} \\
&\quad = \frac{1}{2}W\bigl(\psi(\rho \otimes \sigma,\,\E \otimes \F) + \psi(\rho \otimes \sigma,\,\E \otimes \F)^{\dag}\bigr)W^{\dag} \\
&\quad = \frac{1}{2}\bigl(\psi(\rho,\E) \otimes \psi(\sigma,\F) + \psi(\rho,\E)^{\dag} \otimes \psi(\sigma,\F)^{\dag}\bigr) \\
&\quad = \psi_H(\rho,\E) \otimes \psi_H(\sigma,\F) \\
&\qquad + \psi_{\bar{H}}(\rho,\E) \otimes \psi_{\bar{H}}(\sigma,\F) \, ,
\end{align*}
where the cross terms $\psi_H(\rho,\E) \otimes \psi_{\bar{H}}(\sigma,\F)$ and $\psi_{\bar{H}}(\rho,\E) \otimes \psi_H(\sigma,\F)$ cancel upon summing. Replacing $\psi_{\bar{H}}(\rho,\E)$ and $\psi_{\bar{H}}(\sigma,\F)$ with their commutator expressions from Eq.~\eqref{eq:ah-comm} yields Eq.~\eqref{eq:pdo-parallel-decomp}. Since a tensor product of two linear operators vanishes if and only if at least one factor vanishes, Eq.~\eqref{eq:unsync-def} fails precisely when both commutators are nonzero.
\eprf

In Ref.~\cite{Lie_2025}, Lie and Kwon introduced synchronization in the context of interferometric probes of spacetime states. In their causally agnostic interferometric protocol (equivalently, a scattering circuit), an ancillary qubit $R$ initialized in a superposition $\ket{\phi}_R = \alpha_0\ket{0}_R + \alpha_1\ket{1}_R$ controls the intervention on a dynamics $(\rho,\E) \in \D(A,A')$. On the $\ket{0}_R$ branch the dynamics unfolds unperturbed, while on the $\ket{1}_R$ branch unitary operators $U \in \L(\H_A)$ and $V \in \L(\H_{A'})$ are applied immediately before and after $\E$, respectively. Measuring $R$ in an orthonormal basis $\{\ket{b_+},\ket{b_-}\}$ yields outcome probabilities of the form
\[
\Pr(\pm) = S_{\pm} + 2\operatorname{Re}[A_{\pm}\,I] \, ,
\]
where $S_{\pm} = |\alpha_0\braket{b_{\pm}}{0}|^2 + |\alpha_1\braket{b_{\pm}}{1}|^2$ and $A_{\pm} = \alpha_0^*\alpha_1\braket{0}{b_{\pm}}\braket{b_{\pm}}{1}$ depend only on the ancilla preparation and readout basis, while all dynamical information resides in the complex interference term
\[
I = \mathrm{Tr}\bigl[V\,\E(U\rho)\bigr] = \mathrm{Tr}\bigl[(U \otimes V)\,\psi(\rho,\E)\bigr] \, ,
\]
where $\psi(\rho,\E)$ is the associated spacetime state. When time-reversal symmetry is imposed---so that no external temporal reference frame distinguishes the forward dynamics from its time-reversed unitary dilation---the interference term averages equally over both temporal orientations, yielding
\[
I = \frac{1}{2}\,\mathrm{Tr}\bigl[V\,\E(U\rho) + V\,\E(\rho U)\bigr] = \mathrm{Tr}\bigl[(U \otimes V)\,\psi_H(\rho,\E)\bigr] \, ,
\]
which accesses only the pseudo-density operator $\psi_H(\rho,\E)$ rather than the full spacetime state $\psi(\rho,\E)$.

Under this symmetry, two independent systems evolving in parallel retain undetermined yet aligned temporal orientations, yielding the parallel pseudo-density operator $W\,\psi_H(\rho \otimes \sigma,\,\E \otimes \F)\,W^{\dag}$ appearing in Theorem~\ref{thm:sync-commutator}. By contrast, the factorized tensor product $\psi_H(\rho,\E) \otimes \psi_H(\sigma,\F)$ describes two completely unrelated dynamics whose temporal orientations vary independently. Whenever the commutator term in Eq.~\eqref{eq:pdo-parallel-decomp} is nonzero---that is, whenever the two dynamics are synchronized---the resulting discrepancy allows $(\sigma,\F)$ to serve as an auxiliary temporal reference frame (a `temporal compass') in interferometry, enabling recovery of the anti-Hermitian part $\psi_{\bar{H}}(\rho,\E)$ even in the presence of time-reversal symmetry~\cite{Lie_2025}. In what follows, we turn from interferometric probes to sequential measurements and investigate the spatiotemporal correlations activated by synchronization in such a setting.

\section{Sequential measurements of qubits}

We now examine how the effects of synchronization manifest in the temporal correlations arising from sequential measurements of multi-qubit systems. For this, let $A$ and $A'$ be $n$-qubit systems, so that $\H_A \cong \H_{A'} \cong (\C^2)^{\otimes n}$. Let $\sigma_0 = \mathds{1}$, $\sigma_1 = X$, $\sigma_2 = Y$, and $\sigma_3 = Z$ denote the single-qubit Pauli operators. For each multi-index $\alpha = (\alpha_1,\dots,\alpha_n) \in \{0,1,2,3\}^n$, we write $\sigma_\alpha = \sigma_{\alpha_1} \otimes \dots \otimes \sigma_{\alpha_n}$ for the corresponding $n$-qubit Pauli observable, and let
\begin{equation}\label{eq:pauli-proj}
P_\alpha^{\pm} = \frac{1}{2}(\mathds{1} \pm \sigma_\alpha)
\end{equation}
denote its spectral projectors onto the $\pm1$ eigenspaces of $\sigma_{\alpha}$ (with $P_{(0,\dots,0)}^+ = \mathds{1}$ and $P_{(0,\dots,0)}^- = 0$).

Central to this work will be the following two-time sequential measurement protocol:
\begin{itemize}
\item
System $A$ is prepared in state $\rho\in \S(A)$.
\item
A measurement of $\sigma_\alpha$ is performed on $A$.
\item
The updated state evolves according to a quantum channel $\E \in \CPTP(A,A')$.
\item
A measurement of $\sigma_\beta$ is performed on the output $A'$ of the channel $\E$. 
\end{itemize}
Such a protocol will be referred to as \emph{the sequential measurement of $\sigma_{\alpha}$ followed by $\sigma_{\beta}$ with respect to the dynamics} $(\rho,\E)\in \D(A,A')$. Throughout this work, every measurement of a Pauli observable $\sigma_\alpha$ is implemented via the coarse-grained projective measurement associated with its spectral projectors $\{P_\alpha^+, P_\alpha^-\}$, unless explicitly stated otherwise. Whenever at least two tensor factors of $\sigma_\alpha$ are non-identity operators, this coarse-grained measurement extracts only the parity of $\sigma_\alpha$ corresponding to the product of the individual spin outcomes, without resolving any individual spin. According to the L\"uders state-update rule~\cite{Lu06}, obtaining outcome $a \in \{+1,-1\}$ in the initial measurement of $\sigma_\alpha$ prepares the unnormalized post-measurement state $P_\alpha^a \rho P_\alpha^a$, preserving coherences within the degenerate $a$-eigenspace whenever $n > 1$. All joint probabilities and two-time expectation values are therefore defined with respect to these coarse-grained L\"uders measurements, so that the joint probability of observing outcomes $(a,b) \in \{+1,-1\}^2$ is
\begin{equation}\label{eq:seq-prob}
p(a,b) = \mathrm{Tr}\bigl[P_\beta^b\,\E(P_\alpha^a \rho P_\alpha^a)\bigr] \, .
\end{equation}
In such a case, the two-time expectation value $\langle \sigma_\alpha,\sigma_\beta \rangle$ corresponding to the product of the outcomes of measuring $\sigma_{\alpha}$ followed by $\sigma_{\beta}$ is given by
\[
\langle \sigma_\alpha,\sigma_\beta \rangle = \sum_{a,b \in \{\pm 1\}} ab\,p(a,b)\, ,
\]
and the complex-valued quantity $\mathcal{I}(\sigma_\alpha,\sigma_\beta)$ given by
\[
\mathcal{I}(\sigma_\alpha,\sigma_\beta) = 2\,\mathrm{Tr}\bigl[\E(P_\alpha^+ \rho P_\alpha^-)\sigma_{\beta}\bigr] 
\]
will be referred to as the \emph{temporal interference term}.

The real part of $\mathcal{I}(\sigma_\alpha,\sigma_\beta)$ admits an immediate operational interpretation. Since $\sigma_\beta$, $\rho$, and $P_\alpha^{\pm}$ are Hermitian and $\E$ is Hermiticity-preserving, cyclicity of the trace yields the conjugation identity
\begin{equation}\label{eq:conj-id}
\begin{split}
\overline{\mathcal{I}(\sigma_\alpha,\sigma_\beta)}
&= 2\,\mathrm{Tr}\bigl[\bigl(\sigma_\beta\,\E(P_\alpha^+ \rho P_\alpha^-)\bigr)^{\dag}\bigr] \\
&= 2\,\mathrm{Tr}\bigl[\sigma_\beta\,\E(P_\alpha^- \rho P_\alpha^+)\bigr] \, .
\end{split}
\end{equation}
Writing $\mathcal{P}_\alpha(\rho) = P_\alpha^+ \rho P_\alpha^+ + P_\alpha^- \rho P_\alpha^-$ for the non-selective L\"uders measurement of $\sigma_\alpha$, and using the completeness identity $\rho = (P_\alpha^+ + P_\alpha^-)\rho(P_\alpha^+ + P_\alpha^-)$ to obtain $\rho - \mathcal{P}_\alpha(\rho) = P_\alpha^+ \rho P_\alpha^- + P_\alpha^- \rho P_\alpha^+$, it follows from Eq.~\eqref{eq:conj-id} that
\begin{align*}
\operatorname{Re}\bigl(\mathcal{I}(\sigma_\alpha,\sigma_\beta)\bigr)
&= \frac{1}{2}\bigl(\mathcal{I}(\sigma_\alpha,\sigma_\beta) + \overline{\mathcal{I}(\sigma_\alpha,\sigma_\beta)}\bigr) \\
&= \mathrm{Tr}\bigl[\sigma_\beta\,\E(P_\alpha^+ \rho P_\alpha^- + P_\alpha^- \rho P_\alpha^+)\bigr] \\
&= \mathrm{Tr}\bigl[\sigma_\beta\,\E(\rho)\bigr] - \mathrm{Tr}\bigl[\sigma_\beta\,\E(\mathcal{P}_\alpha(\rho))\bigr] \, ,
\end{align*}
thus $\operatorname{Re}\bigl(\mathcal{I}(\sigma_\alpha,\sigma_\beta)\bigr)$ measures the disturbance induced by the initial measurement of $\sigma_\alpha$ on the subsequent expectation value of $\sigma_\beta$.

The imaginary part of $\mathcal{I}(\sigma_\alpha,\sigma_\beta)$ likewise admits a direct operational interpretation as a linear response function. Indeed, from Eq.~\eqref{eq:pauli-proj}, direct expansion gives $P_\alpha^+ \rho P_\alpha^- - P_\alpha^- \rho P_\alpha^+ = \frac{1}{2}[\sigma_\alpha,\rho]$. Combining this relation with Eq.~\eqref{eq:conj-id} yields
\begin{align*}
\operatorname{Im}\bigl(\mathcal{I}(\sigma_\alpha,\sigma_\beta)\bigr)
&= \frac{1}{2i}\bigl(\mathcal{I}(\sigma_\alpha,\sigma_\beta) - \overline{\mathcal{I}(\sigma_\alpha,\sigma_\beta)}\bigr) \\
&= -i\,\mathrm{Tr}\bigl[\sigma_\beta\,\E(P_\alpha^+ \rho P_\alpha^- - P_\alpha^- \rho P_\alpha^+)\bigr] \\
&= -\frac{i}{2}\,\mathrm{Tr}\bigl[\sigma_\beta\,\E([\sigma_\alpha,\rho])\bigr] \, .
\end{align*}

On the other hand, consider the one-parameter family of unitarily perturbed initial states $\rho(\theta) = e^{-i\theta\sigma_\alpha}\rho\,e^{i\theta\sigma_\alpha}$, whose first-order variation at $\theta = 0$ is
\[
\left.\frac{d}{d\theta}\bigl(e^{-i\theta\sigma_\alpha}\rho\,e^{i\theta\sigma_\alpha}\bigr)\right|_{\theta=0}
= -i\sigma_\alpha\rho + i\rho\sigma_\alpha
= -i[\sigma_\alpha,\rho] \, .
\]
By linearity of $\E$ and the trace, differentiating the resulting final expectation value at $\theta = 0$ yields
\[
\left.\frac{d}{d\theta}\mathrm{Tr}\bigl[\sigma_\beta\,\E\bigl(e^{-i\theta\sigma_\alpha}\rho\,e^{i\theta\sigma_\alpha}\bigr)\bigr]\right|_{\theta=0}
= -i\,\mathrm{Tr}\bigl[\sigma_\beta\,\E([\sigma_\alpha,\rho])\bigr] \, .
\]
Comparing this with the expression for $\operatorname{Im}(\mathcal{I}(\sigma_\alpha,\sigma_\beta))$ above then yields
\begin{equation}\label{eq:linear-response}
\operatorname{Im}\bigl(\mathcal{I}(\sigma_\alpha,\sigma_\beta)\bigr)
= \frac{1}{2}\left.\frac{d}{d\theta}\mathrm{Tr}\bigl[\sigma_\beta\,\E\bigl(e^{-i\theta\sigma_\alpha}\rho\,e^{i\theta\sigma_\alpha}\bigr)\bigr]\right|_{\theta=0} \, .
\end{equation}
As such, whereas $\operatorname{Re}(\mathcal{I}(\sigma_\alpha,\sigma_\beta))$ quantifies the disturbance of $\sigma_\beta$ caused by a non-selective L\"uders measurement of $\sigma_\alpha$, $\operatorname{Im}(\mathcal{I}(\sigma_\alpha,\sigma_\beta))$ measures the linear response of $\sigma_\beta$ to an infinitesimal unitary rotation of $\rho$ generated by $\sigma_\alpha$.

The following result shows how the two-time expectation value $\langle \sigma_{\alpha},\sigma_{\beta} \rangle$ and the imaginary part of the temporal interference term $\mathcal{I}(\sigma_\alpha,\sigma_\beta)$ are encoded in the Hermitian and anti-Hermitian parts of the spacetime state $\psi(\rho,\E)$, respectively.

\bn\label{prop:trace-rep}
Let $(\rho,\E) \in \D(A,A')$ be an $n$-qubit dynamics. For all $\alpha,\beta \in \{0,1,2,3\}^n$,
\begin{align}
\langle \sigma_\alpha,\sigma_\beta \rangle &= \mathrm{Tr}\bigl[(\sigma_\alpha \otimes \sigma_\beta)\,\psi_H(\rho,\E)\bigr] \, , \label{eq:exp-trace} \\
i\,\operatorname{Im}\bigl(\mathcal{I}(\sigma_\alpha,\sigma_\beta)\bigr) &= \mathrm{Tr}\bigl[(\sigma_\alpha \otimes \sigma_\beta)\,\psi_{\bar{H}}(\rho,\E)\bigr] \nonumber \\
&= \frac{1}{2}\,\mathrm{Tr}\bigl[(\sigma_\alpha \otimes \sigma_\beta)\,[\rho \otimes \mathds{1}_{A'},\,\J(\E)]\bigr] \, . \label{eq:im-trace}
\end{align}
In particular,
\begin{equation}\label{eq:kd-trace}
\mathrm{Tr}\bigl[(\sigma_\alpha \otimes \sigma_\beta)\,\psi(\rho,\E)\bigr] = \langle \sigma_\alpha,\sigma_\beta \rangle + i\,\operatorname{Im}\bigl(\mathcal{I}(\sigma_\alpha,\sigma_\beta)\bigr) \, .
\end{equation}
\en

\bprf
Using Eq.~\eqref{eq:pauli-proj}, one verifies directly that
\begin{align*}
P_\alpha^+ \rho P_\alpha^+ - P_\alpha^- \rho P_\alpha^- &= \frac{1}{2}\{\sigma_\alpha,\rho\} \, , \\
P_\alpha^+ \rho P_\alpha^- - P_\alpha^- \rho P_\alpha^+ &= \frac{1}{2}[\sigma_\alpha,\rho] \, .
\end{align*}
From Eq.~\eqref{eq:seq-prob} and the fact that $P_\beta^+ - P_\beta^- = \sigma_\beta$, we have
\begin{align*}
\langle \sigma_\alpha,\sigma_\beta \rangle &= \mathrm{Tr}\bigl[\sigma_\beta\,\E(P_\alpha^+ \rho P_\alpha^+ - P_\alpha^- \rho P_\alpha^-)\bigr] \\
&= \frac{1}{2}\,\mathrm{Tr}\bigl[\sigma_\beta\,\E(\sigma_\alpha \rho + \rho \sigma_\alpha)\bigr] \, .
\end{align*}
Applying Eq.~\eqref{eq:channel-action} together with the cyclic property of the trace yields
\begin{align*}
\mathrm{Tr}\bigl[\sigma_\beta\,\E(\sigma_\alpha \rho)\bigr] &= \mathrm{Tr}\bigl[(\sigma_\alpha \rho \otimes \sigma_\beta)\,\J(\E)\bigr] \\
&= \mathrm{Tr}\bigl[(\sigma_\alpha \otimes \sigma_\beta)\,\psi(\rho,\E)\bigr] \, ,
\end{align*}
and similarly
\begin{align*}
\mathrm{Tr}\bigl[\sigma_\beta\,\E(\rho \sigma_\alpha)\bigr] &= \mathrm{Tr}\bigl[(\rho \sigma_\alpha \otimes \sigma_\beta)\,\J(\E)\bigr] \\
&= \mathrm{Tr}\bigl[(\sigma_\alpha \otimes \sigma_\beta)\,\psi(\rho,\E)^{\dag}\bigr] \, .
\end{align*}
Averaging these two expressions yields Eq.~\eqref{eq:exp-trace}. On the other hand, since $\E$ is Hermiticity-preserving and $\sigma_\beta$ is Hermitian, the complex conjugate of $\mathrm{Tr}[\sigma_\beta\,\E(P_\alpha^+ \rho P_\alpha^-)]$ is $\mathrm{Tr}[\sigma_\beta\,\E(P_\alpha^- \rho P_\alpha^+)]$. Consequently,
\begin{align*}
i\,\operatorname{Im}\bigl(\mathcal{I}(\sigma_\alpha,\sigma_\beta)\bigr) &= \mathrm{Tr}\bigl[\sigma_\beta\,\E(P_\alpha^+ \rho P_\alpha^- - P_\alpha^- \rho P_\alpha^+)\bigr] \\
&= \frac{1}{2}\,\mathrm{Tr}\bigl[\sigma_\beta\,\E(\sigma_\alpha \rho - \rho \sigma_\alpha)\bigr] \\
&= \frac{1}{2}\,\mathrm{Tr}\bigl[(\sigma_\alpha \otimes \sigma_\beta)\,(\psi(\rho,\E) - \psi(\rho,\E)^{\dag})\bigr] \, ,
\end{align*}
which yields Eq.~\eqref{eq:im-trace} via Eqs.~\eqref{eq:anti-herm-part} and~\eqref{eq:ah-comm}. Adding Eqs.~\eqref{eq:exp-trace} and~\eqref{eq:im-trace} establishes Eq.~\eqref{eq:kd-trace}.
\eprf

In the special case of the identity channel $\E = \id_A$, the real and imaginary parts of the two-point correlation function~\eqref{eq:kd-trace} were given a direct operational interpretation in Ref.~\cite{Buscemi_2013} via optimal statistical decompositions into quantum instruments and classical post-processing. For an arbitrary $n$-qubit dynamics $(\rho,\E) \in \D(A,A')$, Eq.~\eqref{eq:im-trace} expresses the imaginary temporal interferences as the Hilbert--Schmidt components of the commutator $[\rho \otimes \mathds{1}_{A'},\,\J(\E)]$ in the $2n$-qubit Pauli basis. Expanding the commutator in this orthogonal basis yields the following representation.

\bn\label{prop:interference-commutator}
For any $n$-qubit dynamics $(\rho,\E) \in \D(A,A')$,
\begin{equation}\label{eq:commutator-pauli-exp}
\bigl[\rho \otimes \mathds{1}_{A'},\,\J(\E)\bigr] = \frac{2i}{4^n} \sum_{\alpha,\beta} \operatorname{Im}\bigl(\mathcal{I}(\sigma_\alpha,\sigma_\beta)\bigr)\,(\sigma_\alpha \otimes \sigma_\beta) \, ,
\end{equation}
where all terms with $\alpha = (0,\dots,0)$ or $\beta = (0,\dots,0)$ vanish. In particular, $[\rho \otimes \mathds{1}_{A'},\,\J(\E)] = 0$ if and only if $\operatorname{Im}(\mathcal{I}(\sigma_\alpha,\sigma_\beta)) = 0$ for all $\alpha,\beta \in \{0,1,2,3\}^n$.
\en

\bprf
Expanding $[\rho \otimes \mathds{1}_{A'},\,\J(\E)]$ in the Pauli basis $\{\sigma_\alpha \otimes \sigma_\beta\}$ gives
\begin{align*}
&\bigl[\rho \otimes \mathds{1}_{A'},\,\J(\E)\bigr] \\
& \qquad = \frac{1}{4^n} \sum_{\alpha,\beta} \mathrm{Tr}\bigl[(\sigma_\alpha \otimes \sigma_\beta)\,[\rho \otimes \mathds{1}_{A'},\,\J(\E)]\bigr]\,(\sigma_\alpha \otimes \sigma_\beta) \, .
\end{align*}
Substituting Eq.~\eqref{eq:im-trace} immediately yields Eq.~\eqref{eq:commutator-pauli-exp}. When $\alpha = (0,\dots,0)$, we have $\sigma_\alpha = \mathds{1}_A$ and hence $[\sigma_\alpha,\rho] = 0$, so $\operatorname{Im}(\mathcal{I}(\mathds{1}_A,\sigma_\beta)) = 0$. When $\beta = (0,\dots,0)$, trace preservation of $\E$ gives $\mathrm{Tr}[\mathds{1}_{A'}\,\E([\sigma_\alpha,\rho])] = \mathrm{Tr}([\sigma_\alpha,\rho]) = 0$, so $\operatorname{Im}(\mathcal{I}(\sigma_\alpha,\mathds{1}_{A'})) = 0$. The equivalence follows from linear independence of the Pauli basis.
\eprf

In the single-qubit case ($n=1$), Proposition~\ref{prop:interference-commutator} reduces Eq.~\eqref{eq:commutator-pauli-exp} to the sum
\begin{equation}\label{eq:single-qubit-commutator}
\bigl[\rho \otimes \mathds{1}_{A'},\,\J(\E)\bigr] = \frac{i}{2} \sum_{i,j=1}^{3} \operatorname{Im}\bigl(\mathcal{I}(\sigma_i,\sigma_j)\bigr)\,(\sigma_i \otimes \sigma_j) \, ,
\end{equation}
thus the commutator $[\rho \otimes \mathds{1}_{A'},\,\J(\E)]$ is completely determined by nine imaginary temporal interferences. As we will show in Subsection~\ref{subsec:black-box}, this expansion enables both the commutator and its Hilbert--Schmidt norm for an unknown single-qubit dynamics to be reconstructed from sequential global parity measurements when paired in parallel with a suitably chosen known auxiliary dynamics whose state--channel commutator is nonzero (so that the two dynamics synchronize whenever the unknown commutator does not vanish).

We now consider the parallel dynamics $(\rho \otimes \sigma,\,\E \otimes \F) \in \D(AB,A'B')$ of an $n$-qubit dynamics $(\rho,\E) \in \D(A,A')$ and an $m$-qubit dynamics $(\sigma,\F) \in \D(B,B')$. Treating $AB$ as an $(n+m)$-qubit system, our sequential measurement protocol applies to any pair of product Pauli observables $\sigma_\alpha \otimes \sigma_\gamma$ and $\sigma_\beta \otimes \sigma_\delta$, with $\alpha,\beta \in \{0,1,2,3\}^n$ and $\gamma,\delta \in \{0,1,2,3\}^m$. Here the initial coarse-grained L\"uders parity measurement projects onto the $\pm 1$ eigenspaces of $\sigma_\alpha \otimes \sigma_\gamma$ via
\[
P_{\alpha\gamma}^{\pm} = \frac{1}{2}(\mathds{1}_{AB} \pm \sigma_\alpha \otimes \sigma_\gamma) = P_\alpha^+ \otimes P_\gamma^{\pm} + P_\alpha^- \otimes P_\gamma^{\mp} \, ,
\]
preserving coherences within each parity eigenspace that separate local measurements of $\sigma_\alpha$ and $\sigma_\gamma$ would destroy. Combining Theorem~\ref{thm:sync-commutator} with Proposition~\ref{prop:trace-rep} yields the following relation between the global parity correlator on $AB$ and the local two-time correlators on $A$ and $B$.

\bn\label{prop:factorization}
Let $(\rho,\E) \in \D(A,A')$ be an $n$-qubit dynamics and let $(\sigma,\F) \in \D(B,B')$ be an $m$-qubit dynamics. For all $\alpha,\beta \in \{0,1,2,3\}^n$ and $\gamma,\delta \in \{0,1,2,3\}^m$, the global two-time Pauli expectation value on the parallel dynamics $(\rho \otimes \sigma,\,\E \otimes \F)$ satisfies
\begin{equation}\label{eq:factorization-law}
\begin{split}
&\langle \sigma_\alpha \otimes \sigma_\gamma,\,\sigma_\beta \otimes \sigma_\delta \rangle_{AB} \\
&\quad = \langle \sigma_\alpha,\sigma_\beta \rangle_A\,\langle \sigma_\gamma,\sigma_\delta \rangle_B \\
&\qquad - \operatorname{Im}\bigl(\mathcal{I}_A(\sigma_\alpha,\sigma_\beta)\bigr)\,\operatorname{Im}\bigl(\mathcal{I}_B(\sigma_\gamma,\sigma_\delta)\bigr) \, ,
\end{split}
\end{equation}
where the subscripts $A$, $B$, and $AB$ denote quantities evaluated with respect to $(\rho,\E)$, $(\sigma,\F)$, and $(\rho \otimes \sigma,\,\E \otimes \F)$, respectively.
\en

\bprf
By Eq.~\eqref{eq:exp-trace} applied to the parallel dynamics $(\rho \otimes \sigma,\,\E \otimes \F)$ and unitary invariance of the trace under $W$, we have
\begin{align*}
&\langle \sigma_\alpha \otimes \sigma_\gamma,\,\sigma_\beta \otimes \sigma_\delta \rangle_{AB} \\
&\quad = \mathrm{Tr}\bigl[(\sigma_\alpha \otimes \sigma_\gamma \otimes \sigma_\beta \otimes \sigma_\delta)\,\psi_H(\rho \otimes \sigma,\,\E \otimes \F)\bigr] \\
&\quad = \mathrm{Tr}\Bigl[\bigl((\sigma_\alpha \otimes \sigma_\beta) \otimes (\sigma_\gamma \otimes \sigma_\delta)\bigr) \\
&\qquad\quad \times W\,\psi_H(\rho \otimes \sigma,\,\E \otimes \F)\,W^{\dag}\Bigr] \, .
\end{align*}
Substituting Eq.~\eqref{eq:pdo-parallel-decomp} and using multiplicativity of the trace over tensor products gives
\begin{align*}
&\langle \sigma_\alpha \otimes \sigma_\gamma,\,\sigma_\beta \otimes \sigma_\delta \rangle_{AB} \\
&\quad = \mathrm{Tr}\bigl[(\sigma_\alpha \otimes \sigma_\beta)\,\psi_H(\rho,\E)\bigr]\,\mathrm{Tr}\bigl[(\sigma_\gamma \otimes \sigma_\delta)\,\psi_H(\sigma,\F)\bigr] \\
&\qquad + \frac{1}{4}\,\mathrm{Tr}\bigl[(\sigma_\alpha \otimes \sigma_\beta)\,[\rho \otimes \mathds{1}_{A'},\,\J(\E)]\bigr] \\
&\qquad\quad \times \mathrm{Tr}\bigl[(\sigma_\gamma \otimes \sigma_\delta)\,[\sigma \otimes \mathds{1}_{B'},\,\J(\F)]\bigr] \, .
\end{align*}
Applying Eqs.~\eqref{eq:exp-trace} and~\eqref{eq:im-trace} to each factor, and noting that $i^2 = -1$, yields Eq.~\eqref{eq:factorization-law}.
\eprf

A direct consequence of Proposition~\ref{prop:factorization} is a factorization property for the two-time expectation value associated with the global sequential parity measurements performed on unsynchronized dynamics. 

\begin{corollary}\label{cor:sync-factorization}
Two multi-qubit dynamics $(\rho,\E) \in \D(A,A')$ and $(\sigma,\F) \in \D(B,B')$ are unsynchronized if and only if
\begin{equation}\label{eq:unsync-pauli-factor}
\langle \sigma_\alpha \otimes \sigma_\gamma,\,\sigma_\beta \otimes \sigma_\delta \rangle_{AB} = \langle \sigma_\alpha,\sigma_\beta \rangle_A\,\langle \sigma_\gamma,\sigma_\delta \rangle_B
\end{equation}
for all Pauli multi-indices $\alpha,\beta \in \{0,1,2,3\}^n$ and $\gamma,\delta \in \{0,1,2,3\}^m$.
\end{corollary}

\bprf
By Theorem~\ref{thm:sync-commutator} and Proposition~\ref{prop:interference-commutator}, $(\rho,\E)$ and $(\sigma,\F)$ are unsynchronized if and only if either $\operatorname{Im}(\mathcal{I}_A(\sigma_\alpha,\sigma_\beta)) = 0$ for all $\alpha,\beta$, or $\operatorname{Im}(\mathcal{I}_B(\sigma_\gamma,\sigma_\delta)) = 0$ for all $\gamma,\delta$. This holds if and only if the product $\operatorname{Im}(\mathcal{I}_A(\sigma_\alpha,\sigma_\beta))\,\operatorname{Im}(\mathcal{I}_B(\sigma_\gamma,\sigma_\delta))$ vanishes for all $\alpha,\beta,\gamma,\delta$, which by Eq.~\eqref{eq:factorization-law} is equivalent to Eq.~\eqref{eq:unsync-pauli-factor}.
\eprf

\begin{remark}\label{rem:classical-factorization}
Equation~\eqref{eq:unsync-pauli-factor} is the direct quantum analogue of statistical factorization for independent classical processes running in parallel. Indeed, consider two independent classical systems $A$ and $B$, with random variables $X$ and $Y$ observed in sequence on $A$ and $W$ and $Z$ observed in sequence on $B$. Writing $\mathbb{E}(U,V)$ for the expectation value of the product of the outcomes of observing a random variable $U$ followed by a random variable $V$, the factorization of the joint distribution $p_{AB}(x,y,w,z) = p_A(x,y)\,p_B(w,z)$ implies that the two-time expectation value for the joint product variables $XW$ and $YZ$ necessarily satisfies
\[
\mathbb{E}(XW,YZ) = \mathbb{E}(X,Y)\,\mathbb{E}(W,Z) \, ,
\]
provided the products $XW$ and $YZ$ are computed from the same local records. By Corollary~\ref{cor:sync-factorization}, unsynchronized quantum dynamics obey this same factorization law for all sequential Pauli parity measurements. When synchronization is present, however, a suitable choice of coarse-grained global parity measurements activates the imaginary temporal interferences of the two independent dynamics, violating the classical factorization identity via the temporal interference term in Eq.~\eqref{eq:factorization-law}.
\end{remark}

\begin{figure}[t] 
\centering
\includegraphics[width=\linewidth]{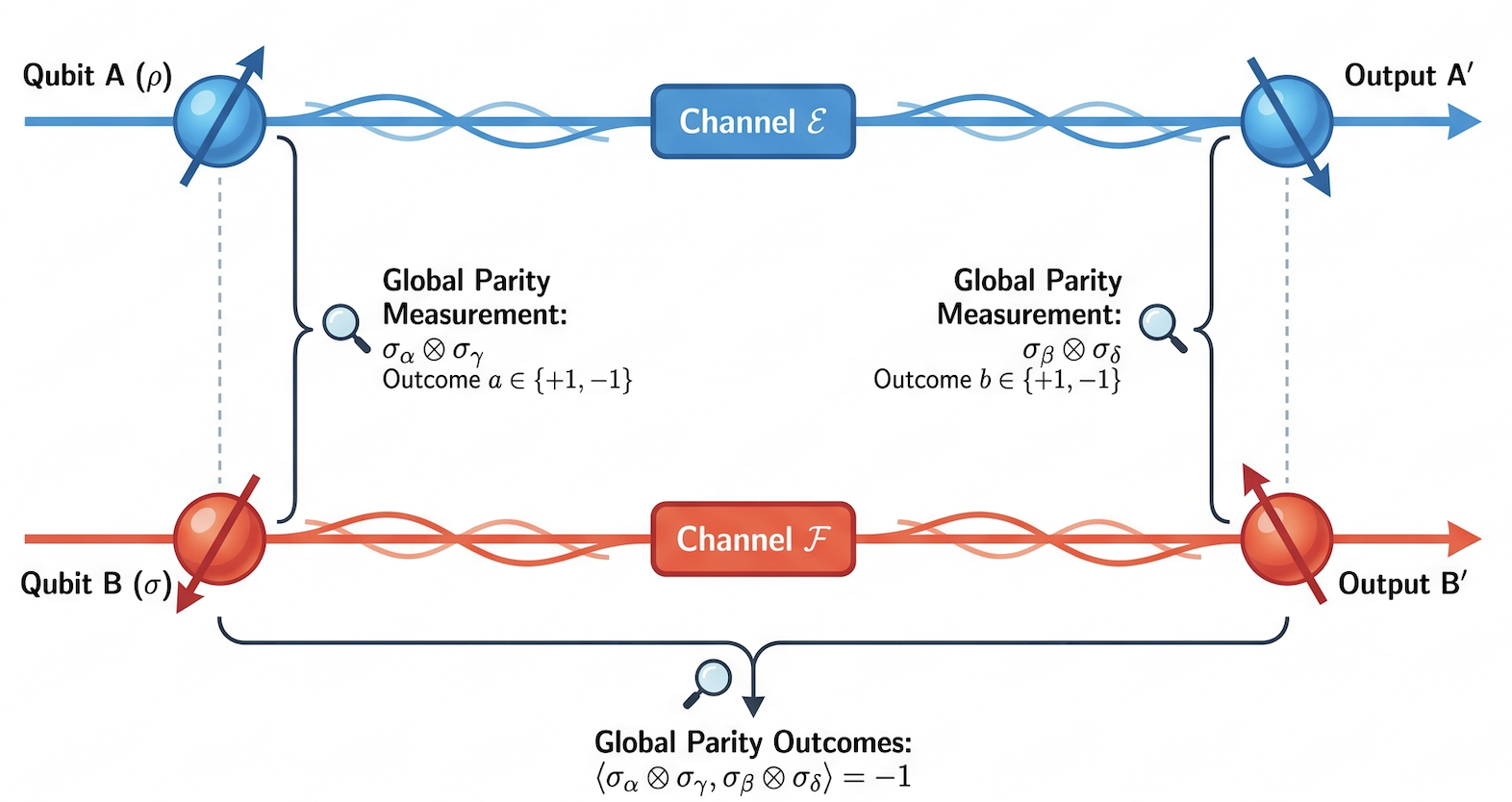}
\caption{\textbf{Operational setup for synchronistic quantum correlations.} Two initially uncorrelated qubits $A$ and $B$, prepared in a product state $\rho \otimes \sigma$, evolve independently in parallel under quantum channels $\E$ and $\F$. Before and after the evolution, coarse-grained global L\"uders parity measurements of $\sigma_\alpha \otimes \sigma_\gamma$ and $\sigma_\beta \otimes \sigma_\delta$ record only the products of the individual spin outcomes, yielding $a, b \in \{+1,-1\}$ without resolving either spin individually. When $(\rho,\E)$ and $(\sigma,\F)$ are synchronized, these global probes activate the imaginary temporal interferences in Eq.~\eqref{eq:factorization-law} and can produce perfect global anti-correlation, $\langle \sigma_\alpha \otimes \sigma_\gamma,\,\sigma_\beta \otimes \sigma_\delta \rangle_{AB} = -1$ (or perfect correlation $+1$), even when the corresponding local sequential spin measurements on $A$ and $B$ each yield pure white noise.}
\label{fig:sync-setup}
\end{figure}

As the following example demonstrates (and as illustrated in Fig.~\ref{fig:sync-setup}), the temporal interference term in Eq.~\eqref{eq:factorization-law} can produce perfect global correlation or anti-correlation ($\pm 1$) even when the corresponding local sequential measurements on each system yield pure white noise.

\bx\label{ex:white-noise}
Consider two single-qubit dynamics $(\rho,\E) = (\dyad{0}{0},\,\E_{\sigma_1})$ on $A$ and $(\sigma,\F) = (\dyad{+}{+},\,\id_B)$ on $B$, where $\E_{\sigma_1}(X) = \sigma_1 X \sigma_1$ is unitary conjugation by $\sigma_1$ and $\ket{+} = \frac{1}{\sqrt{2}}(\ket{0}+\ket{1})$. On system $A$, consider the sequential measurement of $\sigma_1$ followed by $\sigma_2$. The initial marginal expectation value vanishes since $\mathrm{Tr}(\sigma_1 \dyad{0}{0}) = 0$, and the non-selective post-measurement state after measuring $\sigma_1$, namely
\[
\mathcal{P}_1(\dyad{0}{0}) = P_1^+ \dyad{0}{0} P_1^+ + P_1^- \dyad{0}{0} P_1^- = \frac{1}{2}\mathds{1}_A \, ,
\]
is preserved by $\E_{\sigma_1}$, so the final marginal expectation value $\mathrm{Tr}[\sigma_2\,\E_{\sigma_1}(\mathcal{P}_1(\rho))]$ vanishes as well. Moreover, $\frac{1}{2}\{\sigma_1,\dyad{0}{0}\} = \frac{1}{2}\sigma_1$, which gives
\[
\langle \sigma_1,\sigma_2 \rangle_A = \mathrm{Tr}\bigl[\sigma_2\,\E_{\sigma_1}(\tfrac{1}{2}\sigma_1)\bigr] = \frac{1}{2}\,\mathrm{Tr}(\sigma_2 \sigma_1) = 0 \, .
\]
Consequently, the local sequential outcome distribution on $A$ is uniform, $p_A(a,b) = \frac{1}{4}$ for all $a,b \in \{+1,-1\}$. By an analogous calculation for the sequential measurement of $\sigma_3$ followed by $\sigma_2$ on system $B$, both marginals vanish and $\frac{1}{2}\{\sigma_3,\dyad{+}{+}\} = \frac{1}{2}\sigma_3$, yielding $\langle \sigma_3,\sigma_2 \rangle_B = 0$ and a uniform local distribution $p_B(a,b) = \frac{1}{4}$.

To evaluate the temporal interferences, we first note that $2 P_1^+ \dyad{0}{0} P_1^- = \dyad{+}{-} = \frac{1}{2}(\sigma_3 - i\sigma_2)$, which gives
\begin{align*}
\mathcal{I}_A(\sigma_1,\sigma_2) &= \mathrm{Tr}\bigl[\sigma_2\,\E_{\sigma_1}(\tfrac{1}{2}(\sigma_3 - i\sigma_2))\bigr] \\
&= \frac{1}{2}\,\mathrm{Tr}\bigl[\sigma_2(-\sigma_3 + i\sigma_2)\bigr] = i \, .
\end{align*}
Similarly, $2 P_3^+ \dyad{+}{+} P_3^- = \dyad{0}{1} = \frac{1}{2}(\sigma_1 + i\sigma_2)$, yielding
\[
\mathcal{I}_B(\sigma_3,\sigma_2) = \mathrm{Tr}\bigl[\sigma_2\,\id_B(\tfrac{1}{2}(\sigma_1 + i\sigma_2))\bigr] = i \, .
\]
Since $\operatorname{Im}(\mathcal{I}_A(\sigma_1,\sigma_2)) = \operatorname{Im}(\mathcal{I}_B(\sigma_3,\sigma_2)) = 1$, Proposition~\ref{prop:factorization} yields
\[
\langle \sigma_1 \otimes \sigma_3,\,\sigma_2 \otimes \sigma_2 \rangle_{AB} = 0 \cdot 0 - (1)(1) = -1 \, .
\]
Therefore, the sequential global parity measurements of $\sigma_1 \otimes \sigma_3$ followed by $\sigma_2 \otimes \sigma_2$ are perfectly anti-correlated even though the corresponding local sequential measurements on $A$ and $B$ each produce white noise. Replacing $\E_{\sigma_1}$ by $\id_A$ leaves the local distribution on $A$ unchanged as white noise while reversing the sign of $\mathcal{I}_A(\sigma_1,\sigma_2)$ to $-i$, yielding perfect correlation $\langle \sigma_1 \otimes \sigma_3,\,\sigma_2 \otimes \sigma_2 \rangle_{AB} = +1$. By Corollary~\ref{cor:sync-factorization}, neither effect can occur when the dynamics on $A$ and $B$ are unsynchronized.
\ex

Physically, Example~\ref{ex:white-noise} illustrates how coarse-grained global measurements generate useful entanglement by extracting \emph{less} information than separate local probes. Although the two qubits begin in an uncorrelated product state and evolve independently, the initial L\"uders parity measurement projects them onto the degenerate $\pm 1$ eigenspaces of $\sigma_1 \otimes \sigma_3$ without resolving either spin individually, preparing an entangled post-measurement state that preserves inter-system coherence within each parity subspace. The subsequent local evolution $\E_{\sigma_1} \otimes \id_B$ shifts the relative phase of this entangled state so that each initial parity outcome deterministically fixes the opposite outcome of $\sigma_2 \otimes \sigma_2$, producing perfect global anti-correlation. By contrast, if the initial parity were obtained by measuring the two spins separately and coarse-graining their classical outcomes into their product, the post-measurement state would reduce to an incoherent separable mixture, destroying the inter-system coherence and eliminating the perfect correlations so that both final parities occur with equal probability.

This connection between synchronistic correlations and measurement-induced entanglement extends quantitatively to arbitrary mixed product inputs. Given a parallel dynamics $(\rho \otimes \sigma,\,\E \otimes \F) \in \D(AB,A'B')$ and an initial parity observable $\sigma_\alpha \otimes \sigma_\gamma$, let $p_a \tau_a = P_{\alpha\gamma}^a(\rho \otimes \sigma)P_{\alpha\gamma}^a$ denote the unnormalized post-measurement state for outcome $a \in \{+1,-1\}$, and let $\overline{\mathcal{N}} = \sum_a p_a \mathcal{N}(\tau_a)$ be the average entanglement negativity~\cite{Vidal_2002} generated by the initial parity measurement, where $\mathcal{N}(\tau) = (\|\tau^{T_B}\|_1 - 1)/2$ and $\|\cdot\|_1$ denotes the trace norm. Extending the two-time expectation value linearly to arbitrary dichotomic ($\pm 1$-valued) final observables $M \in \L(\H_{A'})$ and $N \in \L(\H_{B'})$, we quantify the failure of the classical factorization identity~\eqref{eq:unsync-pauli-factor} by
\[
\Delta(M,N) = \langle \sigma_\alpha \otimes \sigma_\gamma,\,M \otimes N \rangle_{AB} - \langle \sigma_\alpha, M \rangle_A \langle \sigma_\gamma, N \rangle_B \, .
\]

\bn\label{prop:negativity-bound}
For any multi-qubit dynamics $(\rho,\E) \in \D(A,A')$ and $(\sigma,\F) \in \D(B,B')$ and any initial parity observable $\sigma_\alpha \otimes \sigma_\gamma$,
\begin{equation}\label{eq:negativity-bound}
\max_{M,N}\,|\Delta(M,N)| \le 2\overline{\mathcal{N}} \, ,
\end{equation}
where the maximum is taken over all dichotomic ($\pm 1$) observables $M$ on $A'$ and $N$ on $B'$. Equality holds whenever $\E$ and $\F$ are isometric (in particular, unitary).
\en

A proof of Proposition~\ref{prop:negativity-bound} appears in Appendix~\ref{app:negativity-proof}. This bound shows that measurement-induced entanglement at the initial time is necessary to violate classical factorization on a fixed product input, raising the question of whether synchronistic correlations reduce merely to spatial entanglement generated by the initial parity measurement. Three features show that synchronization captures a genuinely spatiotemporal form of quantum correlation beyond static entanglement.

First, measurement-induced entanglement is neither sufficient to produce a nonzero $\Delta(M,N)$ nor required to survive the subsequent evolution prior to the second measurement. In the setup of Example~\ref{ex:white-noise}---which always prepares a maximally entangled post-measurement state ($\overline{\mathcal{N}} = 1/2$)---replacing $\E_{\sigma_1}$ by complete dephasing in the $\sigma_3$-eigenbasis forces $\Delta(M,N) = 0$ for all $M$ and $N$. Conversely, replacing both channels by complete dephasing in the $\sigma_2$-eigenbasis yields an entanglement-breaking parallel channel that destroys all spatial entanglement prior to readout. Nevertheless, in this case Eq.~\eqref{eq:negativity-bound} is still saturated with perfect global correlation $\langle \sigma_1 \otimes \sigma_3,\,\sigma_2 \otimes \sigma_2 \rangle_{AB} = +1$, even though the corresponding local sequential measurements on $A$ and $B$ each yield white noise. 

Second, Eq.~\eqref{eq:factorization-law} identifies the obstruction to factorization $\Delta(\sigma_\beta,\sigma_\delta) = -\operatorname{Im}(\mathcal{I}_A(\sigma_\alpha,\sigma_\beta))\,\operatorname{Im}(\mathcal{I}_B(\sigma_\gamma,\sigma_\delta))$ with the product of the two local linear-response functions~\eqref{eq:linear-response} associated with $(\rho,\E)$ and $(\sigma,\F)$. Rather than merely reflecting static entanglement created at the initial time, $\Delta(\sigma_\beta,\sigma_\delta)$ directly encodes how each channel propagates an infinitesimal unitary perturbation of its input state, as governed by the individual state--channel commutators $[\rho \otimes \mathds{1}_{A'},\,\J(\E)]$ and $[\sigma \otimes \mathds{1}_{B'},\,\J(\F)]$. Each linear-response factor in $\Delta(\sigma_\beta,\sigma_\delta)$ is thus an intrinsic dynamical property of a single subsystem and can be measured independently on $A$ or $B$ without ever entangling the two systems.

Third, as recalled in Section~\ref{sec:preliminaries}, synchronistic effects also arise in indirect probes of parallel quantum dynamics. In particular, the interferometric protocols of Ref.~\cite{Lie_2025} access synchronization through an ancillary probe without performing any direct measurement on $AB$.

Measurement-induced entanglement is therefore only an operational means of accessing synchronization in sequential protocols, not its origin. Governed by the state--channel commutators in Eq.~\eqref{eq:pdo-parallel-decomp}, synchronization is an intrinsically dynamical phenomenon that cannot be reduced to static spatial entanglement.

\begin{remark}\label{rem:coherent-info}
As synchronistic correlations exhibit holistic behavior when two independent channels $\E$ and $\F$ are composed in parallel, one might suspect that they stem from the same quantum effects responsible for the superadditivity of one-shot quantum capacity~\cite{SuperAddIcPauli2,DephrasureChannel}. Recall that the one-shot quantum capacity of a channel $\E$ is defined by $Q^{(1)}(\E) = \max_{\rho} I_c(\rho,\E)$~\cite{LSD1,LSD2,LSD3}, where the coherent information $I_c(\rho,\E)$~\cite{CoheInf} quantifies the net quantum correlation retained by the output system relative to the environment after transmitting $\rho$ through $\E$. Superadditivity of one-shot quantum capacity refers to the strict inequality $Q^{(1)}(\E \otimes \F) > Q^{(1)}(\E) + Q^{(1)}(\F)$, meaning that there exists a joint input state $\tau \in \S(AB)$ such that $I_c(\tau,\,\E \otimes \F) > \max_{\rho} I_c(\rho,\E) + \max_{\sigma} I_c(\sigma,\F)$. Since coherent information is strictly additive on product inputs, i.e., $I_c(\rho \otimes \sigma,\,\E \otimes \F) = I_c(\rho,\E) + I_c(\sigma,\F)$, achieving superadditivity requires correlations between the channel inputs, which may even be purely classical as in the repetition code of Ref.~\cite{DephrasureChannel}. By contrast, the synchronistic correlations of Proposition~\ref{prop:factorization} and Example~\ref{ex:white-noise} arise for uncorrelated product inputs $\rho \otimes \sigma$ and are unlocked by sequential global parity measurements rather than input correlations. Furthermore, the non-vanishing of $[\rho \otimes \mathds{1}_{A'},\,\J(\E)]$ and positive coherent information are logically independent. In particular, the dynamics $(\frac{1}{d_A}\mathds{1}_A,\id_A)$ achieves maximal coherent information $\log d_A$ yet has vanishing commutator and cannot synchronize, whereas complete dephasing in a basis in which $\rho$ has a nonzero off-diagonal entry satisfies $I_c(\rho,\E) \le 0$ (and has zero quantum capacity) yet has a non-vanishing commutator and can synchronize.
\end{remark}

\section{Synchronization as a communication resource}\label{sec:communication}

Example~\ref{ex:white-noise} shows that two synchronized dynamics can exhibit perfect global two-time correlation even when the corresponding local sequential measurements yield pure white noise. We now show how this disparity between local and global correlations can be exploited as a communication resource, and analyze the operational structure of the global parity measurement that unlocks it.

\subsection{Locally hidden bit encoding}\label{subsec:bit-encoding}

Consider an ensemble of $n$-qubit dynamics $\mathcal{M} = \{p_k,(\rho_k,\E_k)\}_k$ on $(A,A')$, meaning that in each run the dynamics $(\rho_k,\E_k) \in \D(A,A')$ is realized with probability $p_k$. By linearity of the trace, the outcome distribution of any sequential measurement of $\sigma_\alpha$ followed by $\sigma_\beta$ averages over the ensemble as $p(a,b) = \sum_k p_k\,p_k(a,b)$, and the ensemble is represented by the averaged spacetime state $\Psi = \sum_k p_k\,\psi(\rho_k,\E_k)$ with Hermitian and anti-Hermitian parts
\begin{align*}
\Psi_H &= \sum_k p_k\,\psi_H(\rho_k,\E_k) \, , \\
\Psi_{\bar{H}} &= \sum_k p_k\,\psi_{\bar{H}}(\rho_k,\E_k) \, .
\end{align*}

Suppose now that Alice wishes to encode a classical bit $x \in \{0,1\}$ into a single-qubit dynamics on $(A,A')$. For each $\mu \in \{0,1,2,3\}$, let $\E_{\sigma_\mu}(X) = \sigma_\mu X \sigma_\mu$ denote unitary conjugation by $\sigma_\mu$ (so that $\E_{\sigma_0} = \id_A$). To encode $x \in \{0,1\}$, Alice samples $\mu \in \{0,1,2,3\}$ uniformly at random and prepares the dynamics $(\rho_\mu^{(x)},\E_{\sigma_\mu})$, where
\begin{equation}\label{eq:alice-states}
\rho_\mu^{(x)} = \frac{1}{2}\bigl(\mathds{1}_A + (-1)^{x+\mu}\sigma_3\bigr) \, ,
\end{equation}
so that each realization prepares either $\dyad{0}{0}$ or $\dyad{1}{1}$ followed by one of the four Pauli channels. Restricting $\mu$ to $\{1,2\}$ recovers, up to relabeling, the two ensembles in Example~2 of the End Matter of Ref.~\cite{Lie_2025}. Here we include $\mu = 0,3$ as this makes even the ensemble-averaged pseudo-density operator maximally mixed. As the following result demonstrates, the encoded bit $x$ is completely invisible to every local sequential Pauli measurement on $A$, yet can be decoded deterministically in a single run by pairing $A$ with an independently evolving reference qubit $B$ whose dynamics is synchronized with Alice's.

\bn\label{prop:comm-protocol}
Let Alice encode $x \in \{0,1\}$ via the uniform ensemble $\mathcal{M}_x = \{\frac{1}{4},(\rho_\mu^{(x)},\E_{\sigma_\mu})\}_{\mu=0}^3$ on $(A,A')$, with $\rho_\mu^{(x)}$ given by Eq.~\eqref{eq:alice-states}.
\begin{enumerate}[(i)]
\item For both $x \in \{0,1\}$, the ensemble-averaged initial and final states are maximally mixed, $\frac{1}{4}\sum_{\mu=0}^3 \rho_\mu^{(x)} = \frac{1}{2}\mathds{1}_A$ and $\frac{1}{4}\sum_{\mu=0}^3 \E_{\sigma_\mu}(\rho_\mu^{(x)}) = \frac{1}{2}\mathds{1}_{A'}$, and every local sequential measurement of Pauli observables $\sigma_i$ followed by $\sigma_j$ ($i,j \in \{1,2,3\}$) on $A$ yields the uniform distribution
\[
p_A^{(x)}(a,b) = \frac{1}{4} \qquad \text{for all } a,b \in \{+1,-1\} \, .
\]
In particular, no local sequential Pauli measurement on $A$ reveals any information about $x$.
\item Let $B$ be an independent reference qubit undergoing the fixed dynamics $(\sigma,\F) = (\dyad{+}{+},\id_B)$. Then $(\sigma,\F)$ is synchronized with every realization $(\rho_\mu^{(x)},\E_{\sigma_\mu}) \in \mathcal{M}_x$, and the sequential global parity measurement of $\sigma_1 \otimes \sigma_3$ followed by $\sigma_2 \otimes \sigma_2$ on the parallel dynamics $(\rho_\mu^{(x)} \otimes \sigma,\,\E_{\sigma_\mu} \otimes \F)$ satisfies
\[
\langle \sigma_1 \otimes \sigma_3,\,\sigma_2 \otimes \sigma_2 \rangle_{AB} = (-1)^x \, .
\]
Consequently, the product $ab$ of the two parity outcomes satisfies $ab = (-1)^x$ with probability $1$, enabling a global observer Charlie to decode $x$ deterministically in a single run.
\end{enumerate}
\en

A proof of Proposition~\ref{prop:comm-protocol} appears in Appendix~\ref{app:comm-proof}. The maximally mixed marginals in item~(i) ensure that $x$ is hidden not only from sequential Pauli probes, but also from any single-time measurement on $A$ or $A'$ alone, including arbitrary generalized measurements (POVMs) and full single-time state tomography. In this respect, the protocol mirrors superdense coding, where classical bits are encoded into orthogonal entangled states whose maximally mixed reduced states conceal the message from local probes while leaving it accessible to joint measurements. 

From the spacetime-state perspective, the assignment of a spacetime state to a dynamics extends convex-linearly to ensembles of dynamics, mapping a probabilistic mixture of dynamics to the corresponding convex combination of their spacetime states. As computed in Appendix~\ref{app:comm-proof}, the ensemble-averaged spacetime state $\Psi^{(x)}$ associated with $\mathcal{M}_x$ is then given by
\begin{align*}
\Psi^{(x)} &= \frac{1}{4}\sum_{\mu=0}^3 \psi(\rho_\mu^{(x)},\E_{\sigma_\mu}) \\
&= \frac{1}{4}\mathds{1}_A \otimes \mathds{1}_{A'} - \frac{i}{4}(-1)^x(\sigma_1 \otimes \sigma_2) \, ,
\end{align*}
whose Hermitian and anti-Hermitian parts are 
\[
\Psi_H^{(x)} = \frac{1}{4}\mathds{1}_A \otimes \mathds{1}_{A'} \quad \text{and} \quad \Psi_{\bar{H}}^{(x)} = -\frac{i}{4}(-1)^x(\sigma_1 \otimes \sigma_2)\, .
\]
It then follows from Proposition~\ref{prop:trace-rep} that for all $i,j \in \{1,2,3\}$ we have
\[
\langle \sigma_i,\sigma_j \rangle_A^{(x)} = \mathrm{Tr}\bigl[(\sigma_i \otimes \sigma_j)\,\Psi_H^{(x)}\bigr] = 0 \, .
\]
As such, local sequential Pauli measurements on $A$ yield white noise, reflecting the fact that the encoded bit resides entirely in the sign of $\Psi_{\bar{H}}^{(x)}$. Notably, while the initial parity measurement in item~(ii) prepares a maximally entangled conditional state for each fixed realization $\mu$, averaging over $\mu$ leaves a separable state since the averaged input on $A$ is maximally mixed, with the classical label $\mu$ correlating the preparation and the subsequent channel. Moreover, synchronization between Alice's dynamics and the reference dynamics on $B$ is essential for accessing this hidden sign, since by Corollary~\ref{cor:sync-factorization} no unsynchronized reference dynamics could recover any information about $x$ through sequential global parity measurements.

Even beyond Pauli observables, Charlie cannot decode $x$ deterministically on $A$ alone. Suppose he attempts to guess a uniformly random bit $x$ via an arbitrary initial L\"uders measurement on $A$, followed by any adaptive final measurement and classical guessing rule, and let $p_{\mathrm{succ}}$ denote his probability of guessing correctly. Physically, his performance is still limited by a mismatch between encoding and transmission. Alice encodes $x$ along $\sigma_3$, whereas averaging over the hidden random Pauli channels retains only the $\sigma_2$-component of the post-measurement $x$-dependent signal. A passive measurement can therefore relay $x$ only by projecting onto a tilted direction, which inevitably weakens the signal. As derived in Appendix~\ref{app:single-qubit-bound}, this caps the guessing probability at $p_{\mathrm{succ}} \le 3/4$, attained by measuring $(\sigma_2 + \sigma_3)/\sqrt{2}$ initially and $\sigma_2$ finally, then guessing $x = 0$ for final outcome $+1$ and $x = 1$ for final outcome $-1$. Pairing $A$ with a synchronized reference qubit $B$ thus outperforms every passive single-qubit L\"uders measurement (by realizing $p_{\mathrm{succ}} = 1$ versus $3/4$). By contrast, an active coherent intervention before the channel avoids this loss on $A$ alone, as the unitary $V = e^{i\pi\sigma_1/4}$ maps $\sigma_3$ directly onto $\sigma_2$ and enables deterministic decoding via a final $\sigma_2$ measurement.

\subsection{Nonlocality of the initial parity measurement and ancilla-mediated circuit} \label{subsec:luders-circuit}

A key asymmetry separates the two parity measurements in Charlie's decoding protocol. At the final time, the spectral projectors of $\sigma_\beta \otimes \sigma_\delta$ decompose as $P_{\beta\delta}^b = P_\beta^+ \otimes P_\delta^b + P_\beta^- \otimes P_\delta^{-b}$, so for any final state $\tau' \in \S(A'B')$,
\[
\mathrm{Tr}\bigl[P_{\beta\delta}^b\,\tau'\bigr] = \mathrm{Tr}\bigl[(P_\beta^+ \otimes P_\delta^b)\,\tau'\bigr] + \mathrm{Tr}\bigl[(P_\beta^- \otimes P_\delta^{-b})\,\tau'\bigr] \, .
\]
Since no further dynamics follow the final measurement, Charlie can implement it with independent local apparatuses measuring $\sigma_\beta$ on $A'$ and $\sigma_\delta$ on $B'$ and multiplying their classical outcomes $b = b_{A'} b_{B'}$.

The initial parity measurement of $\sigma_\alpha \otimes \sigma_\gamma$, however, cannot be replaced by independent local apparatuses. If Charlie instead performs separate local L\"uders measurements of $\sigma_\alpha$ on $A$ and $\sigma_\gamma$ on $B$ and sets $a = a_A a_B$, obtaining $(a_A,a_B)$ updates $\rho \otimes \sigma$ to $(P_\alpha^{a_A}\rho P_\alpha^{a_A}) \otimes (P_\gamma^{a_B}\sigma P_\gamma^{a_B})$. Evolving under $\E \otimes \F$ and measuring $\sigma_\beta \otimes \sigma_\delta$ then yields the factorized expectation value
\begin{align*}
&\sum_{a_A,a_B } a_A a_B\,\mathrm{Tr}\bigl[\sigma_\beta\,\E(P_\alpha^{a_A}\rho P_\alpha^{a_A})\bigr]\,\mathrm{Tr}\bigl[\sigma_\delta\,\F(P_\gamma^{a_B}\sigma P_\gamma^{a_B})\bigr] \\
&\qquad = \langle \sigma_\alpha,\sigma_\beta \rangle_A\,\langle \sigma_\gamma,\sigma_\delta \rangle_B \, ,
\end{align*}
eliminating the interference term in Eq.~\eqref{eq:factorization-law} completely. In the communication protocol of Proposition~\ref{prop:comm-protocol}, the two local outcome records are then independent of $x$, leaving Charlie no better off than random guessing. In fact, a stronger obstruction holds, namely, that the initial L\"uders parity instrument itself cannot be realized by any local operations and classical communication (LOCC) between $A$ and $B$.

\bn\label{prop:non-locc}
Let $\sigma_\alpha$ and $\sigma_\gamma$ be non-identity Pauli observables on an $n$-qubit system $A$ and an $m$-qubit system $B$, respectively. The L\"uders parity instrument $\{\Phi_{\alpha\gamma}^+,\Phi_{\alpha\gamma}^-\}$ defined by $\Phi_{\alpha\gamma}^{\pm}(\tau) = P_{\alpha\gamma}^{\pm}\,\tau\,P_{\alpha\gamma}^{\pm}$ is not separable across the bipartition $A|B$, and therefore cannot be implemented by LOCC (or by independent local apparatuses on $A$ and $B$).
\en

\bprf
Suppose on the contrary that $\Phi_{\alpha\gamma}^+$ admits a separable Kraus representation $\Phi_{\alpha\gamma}^+(\tau) = \sum_r (L_r \otimes M_r)\,\tau\,(L_r \otimes M_r)^{\dag}$ with $L_r \in \L(\H_A)$ and $M_r \in \L(\H_B)$. Since $\Phi_{\alpha\gamma}^+$ is defined by the single Kraus operator $P_{\alpha\gamma}^+$, unitary freedom of Kraus representations~\cite{NiCh11} implies that $L_r \otimes M_r = c_r P_{\alpha\gamma}^+$ for some scalars $c_r \in \C$ satisfying $\sum_r |c_r|^2 = 1$. Choosing an index $r$ with $c_r \neq 0$ yields $P_{\alpha\gamma}^+ = (c_r^{-1} L_r) \otimes M_r$, a simple tensor. However, since $\sigma_\alpha \neq \mathds{1}_A$ and $\sigma_\gamma \neq \mathds{1}_B$, the pairs $\{\mathds{1}_A,\sigma_\alpha\}$ and $\{\mathds{1}_B,\sigma_\gamma\}$ are each linearly independent, so $P_{\alpha\gamma}^+ = \frac{1}{2}(\mathds{1}_A \otimes \mathds{1}_B + \sigma_\alpha \otimes \sigma_\gamma)$ has operator Schmidt rank $2$ and cannot factor as a single tensor product. The identical argument applies to $\Phi_{\alpha\gamma}^-$. Since every LOCC instrument consists of separable completely positive maps, $\{\Phi_{\alpha\gamma}^+,\Phi_{\alpha\gamma}^-\}$ cannot be realized by LOCC.
\eprf

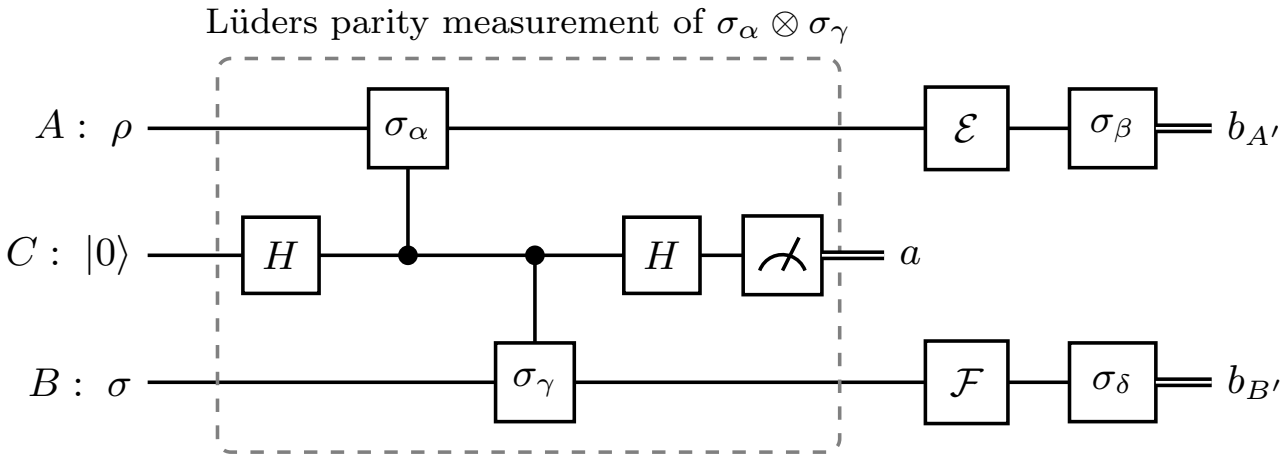
\begin{figure}[t]
\centering
\begin{adjustbox}{max width=\linewidth}
\begin{tikzpicture}[>=stealth, thick]
  \draw (0,2.0) -- (7.6,2.0);
  \draw (0,1.0) -- (5.0,1.0);
  \draw (0,0.0) -- (7.6,0.0);

  \node[left] at (0,2.0) {$A:\;\rho$};
  \node[left] at (0,1.0) {$C:\;\ket{0}$};
  \node[left] at (0,0.0) {$B:\;\sigma$};

  \draw[dashed, rounded corners=3pt, gray] (0.55,-0.55) rectangle (5.45,2.55);
  \node[above, font=\footnotesize] at (3.0,2.55) {L\"uders parity measurement of $\sigma_\alpha \otimes \sigma_\gamma$};

  \node[draw, fill=white, minimum size=0.6cm] at (1.05,1.0) {$H$};

  \fill (2.05,1.0) circle (2.2pt);
  \draw (2.05,1.0) -- (2.05,2.0);
  \node[draw, fill=white, minimum size=0.62cm] at (2.05,2.0) {$\sigma_\alpha$};

  \fill (3.05,1.0) circle (2.2pt);
  \draw (3.05,1.0) -- (3.05,0.0);
  \node[draw, fill=white, minimum size=0.62cm] at (3.05,0.0) {$\sigma_\gamma$};

  \node[draw, fill=white, minimum size=0.6cm] at (4.05,1.0) {$H$};

  \node[draw, fill=white, minimum size=0.62cm] (mC) at (5.0,1.0) {};
  \draw (4.82,0.88) arc (160:20:0.19);
  \draw (5.0,0.88) -- (5.13,1.14);
  \draw[double] (5.31,1.0) -- (5.8,1.0) node[right] {$a$};

  \node[draw, fill=white, minimum size=0.65cm] at (6.45,2.0) {$\E$};
  \node[draw, fill=white, minimum size=0.65cm] at (6.45,0.0) {$\F$};

  \node[draw, fill=white, minimum width=0.68cm, minimum height=0.62cm] at (7.6,2.0) {$\sigma_\beta$};
  \node[draw, fill=white, minimum width=0.68cm, minimum height=0.62cm] at (7.6,0.0) {$\sigma_\delta$};
  \draw[double] (7.94,2.0) -- (8.38,2.0) node[right] {$b_{A'}$};
  \draw[double] (7.94,0.0) -- (8.38,0.0) node[right] {$b_{B'}$};
\end{tikzpicture}
\end{adjustbox}
\caption{\textbf{Ancilla-mediated L\"uders circuit for the sequential global parity measurement.} An ancillary qubit $C$ initialized in $\ket{0}$ interacts sequentially with $A$ and $B$ via controlled-$\sigma_\alpha$ and controlled-$\sigma_\gamma$ gates bracketed by Hadamard gates $H$, and is measured in the computational basis to yield the initial parity outcome $a \in \{+1,-1\}$ without resolving $\sigma_\alpha$ or $\sigma_\gamma$ individually. After independent evolution under $\E$ and $\F$, local measurements of $\sigma_\beta$ on $A'$ and $\sigma_\delta$ on $B'$ yield $b = b_{A'}b_{B'}$ (double lines denote classical outcomes). In the communication protocol of Proposition~\ref{prop:comm-protocol}, setting $\sigma_\alpha = \sigma_1$, $\sigma_\gamma = \sigma_3$, and $\sigma_\beta = \sigma_\delta = \sigma_2$ yields $ab = (-1)^x$ deterministically.}
\label{fig:luders-circuit}
\end{figure}

Although the initial L\"uders parity measurement cannot be performed with independent local apparatuses, it can be implemented cleanly without any direct interaction between $A$ and $B$ by mediating the measurement through a single ancillary qubit $C$~\cite{Lu06,NiCh11,Saira_2014}. As depicted in Fig.~\ref{fig:luders-circuit}, initialize $C$ in $\ket{0}_C$ and apply the unitary
\[
V_{\alpha\gamma} = (\mathds{1}_{AB} \otimes H_C)\,U_{\alpha\gamma}\,(\mathds{1}_{AB} \otimes H_C) \, ,
\]
where $H_C = \frac{1}{\sqrt{2}}(\sigma_1 + \sigma_3)$ is the Hadamard gate on $C$ and $U_{\alpha\gamma}$ is the controlled-$(\sigma_\alpha \otimes \sigma_\gamma)$ gate with control $C$ and target $AB$,
\begin{align*}
U_{\alpha\gamma} &= \mathds{1}_{AB} \otimes \dyad{0}{0}_C + (\sigma_\alpha \otimes \sigma_\gamma) \otimes \dyad{1}{1}_C \\
&= \bigl(\mathds{1}_{AB} \otimes \dyad{0}{0}_C + (\sigma_\alpha \otimes \mathds{1}_B) \otimes \dyad{1}{1}_C\bigr) \\
&\quad \times \bigl(\mathds{1}_{AB} \otimes \dyad{0}{0}_C + (\mathds{1}_A \otimes \sigma_\gamma) \otimes \dyad{1}{1}_C\bigr) \, .
\end{align*}
This factorization shows that $U_{\alpha\gamma}$ decomposes into two commuting controlled gates, coupling $C$ first to $A$ and then to $B$ (for the communication protocol with $\sigma_\alpha \otimes \sigma_\gamma = \sigma_1 \otimes \sigma_3$, these are a single controlled-$X$ gate on $A$ and a single controlled-$Z$ gate on $B$).

Measuring the ancilla $C$ in the computational basis $\{\ket{0}_C,\ket{1}_C\}$ acts on any joint state $\tau \in \S(AB)$ via the Kraus operators $K_m = (\mathds{1}_{AB} \otimes \bra{m}_C)\,V_{\alpha\gamma}\,(\mathds{1}_{AB} \otimes \ket{0}_C)$ for $m \in \{0,1\}$. Using $H_C\ket{0}_C = \ket{+}_C$ and $H_C\ket{1}_C = \ket{-}_C$, direct evaluation gives
\begin{align*}
K_0 &= (\mathds{1}_{AB} \otimes \bra{+}_C)\,U_{\alpha\gamma}\,(\mathds{1}_{AB} \otimes \ket{+}_C) \\
    &= \frac{1}{2}\bigl(\mathds{1}_{AB} + \sigma_\alpha \otimes \sigma_\gamma\bigr) = P_{\alpha\gamma}^+ \, , \\
K_1 &= (\mathds{1}_{AB} \otimes \bra{-}_C)\,U_{\alpha\gamma}\,(\mathds{1}_{AB} \otimes \ket{+}_C) \\
    &= \frac{1}{2}\bigl(\mathds{1}_{AB} - \sigma_\alpha \otimes \sigma_\gamma\bigr) = P_{\alpha\gamma}^- \, .
\end{align*}
Assigning parity outcome $a = +1$ to $\ket{0}_C$ and $a = -1$ to $\ket{1}_C$ therefore updates $\tau = \rho \otimes \sigma$ to the unnormalized post-measurement state $P_{\alpha\gamma}^a(\rho \otimes \sigma)P_{\alpha\gamma}^a$. Therefore, the ancilla-mediated circuit of Fig.~\ref{fig:luders-circuit} extracts the joint parity of $\sigma_\alpha \otimes \sigma_\gamma$ while preserving the coherences within each parity eigenspace on which the synchronistic correlations of Proposition~\ref{prop:factorization} depend.

\section{Semi-classical dynamics and measurement--channel compatibility}\label{sec:semi-classical}

Although quantum synchronization was introduced in Definition~\ref{def:sync} as a relational property of a pair of dynamics $(\rho,\E)$ and $(\sigma,\F)$, Theorem~\ref{thm:sync-commutator} shows that it reduces to an intrinsic condition on each individual dynamics. In particular, $(\rho,\E)$ can synchronize with another dynamics if and only if $[\rho \otimes \mathds{1}_{A'},\,\J(\E)] \neq 0$, in which case it synchronizes with every other dynamics whose commutator is likewise nonzero. Conversely, a dynamics whose commutator vanishes is incapable of synchronizing with any other dynamics.

\bd\label{def:semi-classical}
A quantum dynamics $(\rho,\E) \in \D(A,A')$ is said to be \emph{semi-classical} if
\begin{equation}\label{eq:semi-classical-def}
\bigl[\rho \otimes \mathds{1}_{A'},\,\J(\E)\bigr] = 0 \, .
\end{equation}
\ed

By Eq.~\eqref{eq:ah-comm}, a dynamics $(\rho,\E)$ is semi-classical if and only if its spacetime state $\psi(\rho,\E)$ is Hermitian, or equivalently $\psi(\rho,\E) = \psi_H(\rho,\E)$. Physically, Eq.~\eqref{eq:semi-classical-def} is a necessary condition for $(\rho,\E)$ to admit a classical stochastic representation. Indeed, if there exist orthonormal bases $\{\ket{i}_A\}_{i=1}^{d_A}$ and $\{\ket{j}_{A'}\}_{j=1}^{d_{A'}}$, a probability distribution $\{p_i\}$, and a stochastic matrix $\{p(j|i)\}$ such that $\rho = \sum_i p_i\dyad{i}{i}_A$ and $\E(X) = \sum_{i,j} p(j|i)\bra{i}X\ket{i}\dyad{j}{j}_{A'}$, then $\J(\E) = \sum_{i,j} p(j|i)\dyad{i}{i}_A \otimes \dyad{j}{j}_{A'}$, which manifestly commutes with $\rho \otimes \mathds{1}_{A'}$. The condition~\eqref{eq:semi-classical-def} is nevertheless weaker than full classicality for two reasons. First, the conditional output states on $A'$ associated with distinct eigenspaces of $\rho$ need not commute with one another. Second, whenever $\rho$ has degenerate eigenvalues, $\E$ may act coherently---and even unitarily---within each degenerate eigenspace. For instance, $(\frac{1}{d_A}\mathds{1}_A,\id_A)$ satisfies Eq.~\eqref{eq:semi-classical-def} even though its spacetime state $\frac{1}{d_A}{\tt SWAP}$ has negative eigenvalues for $d_A > 1$.

To give Eq.~\eqref{eq:semi-classical-def} a direct operational meaning independent of the spacetime-state formalism, we turn to the notion of measurement--channel compatibility~\cite{Heinosaari_2013,Heinosaari_2017,GPS21,BKMPT23,Guhne_2023}. Recall that a measurement on $A$ with finitely many outcomes is described by a positive operator-valued measure (POVM) $\mathsf{M} = \{M_k\}_{k=1}^r$, where $M_k \in \L(\H_A)$ are positive semidefinite operators satisfying $\sum_{k=1}^r M_k = \mathds{1}_A$.

\bd\label{def:compatibility}
A POVM $\mathsf{M} = \{M_k\}_{k=1}^r$ on $A$ and a quantum channel $\E \in \CPTP(A,A')$ are said to be \emph{compatible} if there exists a quantum instrument $\{\mathcal{I}_k\}_{k=1}^r$---that is, a collection of completely positive linear maps $\mathcal{I}_k : \L(\H_A) \to \L(\H_{A'})$---such that $\sum_{k=1}^r \mathcal{I}_k = \E$ and
\[
\mathrm{Tr}\bigl[\mathcal{I}_k(X)\bigr] = \mathrm{Tr}[M_k X]
\]
for all $X \in \L(\H_A)$ and all $k \in \{1,\dots,r\}$.
\ed

Equivalently, $\mathsf{M}$ and $\E$ are compatible if and only if there exists an auxiliary classical register $R$ with orthonormal basis $\{\ket{k}_R\}_{k=1}^r$ and a single joint quantum channel $\widetilde{\E} \in \CPTP(A,A'R)$ satisfying
\begin{align*}
\mathrm{Tr}_R\bigl[\widetilde{\E}(X)\bigr] &= \E(X) \, , \\
\mathrm{Tr}_{A'}\bigl[\widetilde{\E}(X)\bigr] &= \sum_{k=1}^r \mathrm{Tr}[M_k X]\,\dyad{k}{k}_R
\end{align*}
for all $X \in \L(\H_A)$. Indeed, any compatible instrument $\{\mathcal{I}_k\}_{k=1}^r$ defines such a joint channel via $\widetilde{\E}(X) = \sum_{k=1}^r \mathcal{I}_k(X) \otimes \dyad{k}{k}_R$, and conversely any joint channel $\widetilde{\E} \in \CPTP(A,A'R)$ induces a compatible instrument via $\mathcal{I}_k(X) = \mathrm{Tr}_R[(\mathds{1}_{A'} \otimes \dyad{k}{k}_R)\widetilde{\E}(X)]$. Operationally, compatibility therefore means that a single physical process can realize $\E$ while simultaneously recording the outcomes of $\mathsf{M}$ on an auxiliary register without disturbing the action of $\E$ on any input state.

Now let $\rho \in \S(A)$ have spectral decomposition
\[
\rho = \sum_{k=1}^r \lambda_k \Pi_k \, ,
\]
where $\lambda_1,\dots,\lambda_r \in [0,1]$ are the \emph{distinct} eigenvalues of $\rho$ (including $0$ whenever $\rho$ is not of full rank) and $\{\Pi_k\}_{k=1}^r$ are the corresponding mutually orthogonal eigenprojectors satisfying $\Pi_k \Pi_l = \delta_{kl}\Pi_k$ and $\sum_{k=1}^r \Pi_k = \mathds{1}_A$. We refer to the projective measurement $\mathsf{P}_\rho = \{\Pi_k\}_{k=1}^r$ as the \emph{spectral measurement} of $\rho$, and we let
\[
\mathcal{P}_\rho(X) = \sum_{k=1}^r \Pi_k X \Pi_k
\]
denote the associated non-selective L\"uders (pinching) channel. Notice that both $\mathsf{P}_\rho$ and $\mathcal{P}_\rho$ are uniquely determined by $\rho$, even when $\rho$ has degenerate eigenvalues. The following theorem establishes an exact equivalence between semi-classicality, channel invariance under $\mathcal{P}_\rho$, measurement--channel compatibility, and the impossibility of synchronization.

\bt\label{thm:semi-classical-compat}
Let $(\rho,\E) \in \D(A,A')$ be a quantum dynamics on finite-dimensional systems, with spectral measurement $\mathsf{P}_\rho = \{\Pi_k\}_{k=1}^r$ and pinching channel $\mathcal{P}_\rho$. The following statements are equivalent.
\begin{enumerate}[(i)]
\item $(\rho,\E)$ is semi-classical, i.e., $[\rho \otimes \mathds{1}_{A'},\,\J(\E)] = 0$.
\item The channel $\E$ is invariant under pre-composition with $\mathcal{P}_\rho$, i.e.,
\begin{equation}\label{eq:pinching-inv}
\E = \E \circ \mathcal{P}_\rho \, .
\end{equation}
\item The spectral measurement $\mathsf{P}_\rho$ is compatible with $\E$.
\item $(\rho,\E)$ is unsynchronized with every quantum dynamics $(\sigma,\F) \in \D(B,B')$ on any finite-dimensional systems $B$ and $B'$.
\end{enumerate}
\et

A proof of Theorem~\ref{thm:semi-classical-compat} appears in Appendix~\ref{app:semi-classical-proof}. Notice that while $\mathcal{P}_\rho(\rho) = \rho$ always holds on the initial state $\rho$ itself, condition~\eqref{eq:pinching-inv} requires $\E(\mathcal{P}_\rho(X)) = \E(X)$ for \emph{all} inputs $X \in \L(\H_A)$. Operationally, semi-classicality therefore means that $\E$ completely erases all coherences between distinct eigenspaces of $\rho$, so that measuring $\mathsf{P}_\rho$ prior to $\E$ causes no disturbance to the channel. For example, any superposition of two eigenvectors belonging to distinct eigenvalues of $\rho$ must yield the same channel output as the corresponding incoherent mixture, regardless of the relative phase. When $\rho$ has non-degenerate spectrum or when $\E$ is isometric, this condition imposes tight structural constraints on $(\rho,\E)$.

\begin{corollary}\label{cor:semi-classical-cases}
Let $(\rho,\E) \in \D(A,A')$ be a quantum dynamics.
\begin{enumerate}[(i)]
\item If $\E$ is an isometric channel---in particular, if $\E$ is unitary---then $(\rho,\E)$ is semi-classical if and only if $\rho = \frac{1}{d_A}\mathds{1}_A$ is maximally mixed.
\item If $\rho$ has $d_A$ distinct eigenvalues with orthonormal eigenbasis $\{\ket{k}\}_{k=1}^{d_A}$, then $(\rho,\E)$ is semi-classical if and only if $\E$ is a measure-and-prepare channel in that basis, meaning $\E(X) = \sum_{k=1}^{d_A} \bra{k}X\ket{k}\,\tau_k$ for some states $\tau_k \in \S(A')$. In particular, a single-qubit dynamics $(\rho,\E)$ is semi-classical if and only if either $\rho = \frac{1}{2}\mathds{1}_A$ or $\E$ is a measure-and-prepare channel in the eigenbasis of $\rho$.
\end{enumerate}
\end{corollary}

\bprf
\emph{(i)} Writing $\E(X) = V X V^{\dag}$ with $V^{\dag} V = \mathds{1}_A$, left- and right-multiplying Eq.~\eqref{eq:pinching-inv} by $V^{\dag}$ and $V$ shows that $\E = \E \circ \mathcal{P}_\rho$ holds if and only if $\mathcal{P}_\rho = \id_A$. This occurs precisely when $\rho$ has a single distinct eigenvalue, i.e., $\rho = \frac{1}{d_A}\mathds{1}_A$.

\emph{(ii)} When $\rho$ has $d_A$ distinct eigenvalues, each eigenprojector has rank $1$, $\Pi_k = \dyad{k}{k}$, so Eq.~\eqref{eq:pinching-inv} reads $\E(X) = \sum_{k=1}^{d_A} \bra{k}X\ket{k}\,\E(\dyad{k}{k})$. Setting $\tau_k = \E(\dyad{k}{k}) \in \S(A')$ gives the measure-and-prepare form; conversely, any such channel clearly satisfies $\E = \E \circ \mathcal{P}_\rho$. For a single qubit ($d_A = 2$), every state $\rho \in \S(A)$ either is maximally mixed or has two distinct eigenvalues, yielding the stated dichotomy.
\eprf

\bx\label{ex:depolarizing}
Consider the $d_A$-dimensional depolarizing channel $\E_p \in \CPTP(A,A)$ defined for $p \in [0,1]$ by
\[
\E_p(X) = (1-p)X + p\,\mathrm{Tr}(X)\frac{\mathds{1}_A}{d_A} \, .
\]
Since the pinching channel $\mathcal{P}_\rho$ is trace-preserving, we have
\[
\E_p(X) - (\E_p \circ \mathcal{P}_\rho)(X) = (1-p)\bigl(X - \mathcal{P}_\rho(X)\bigr)
\]
for all $X \in \L(\H_A)$. By Theorem~\ref{thm:semi-classical-compat}, $(\rho,\E_p)$ is semi-classical if and only if either $p = 1$ or $\mathcal{P}_\rho = \id_A$ (equivalently, $\rho = \frac{1}{d_A}\mathds{1}_A$). In particular, for any non-maximally mixed initial state $\rho \neq \frac{1}{d_A}\mathds{1}_A$, the depolarizing dynamics $(\rho,\E_p)$ is semi-classical if and only if $\E_p$ is completely depolarizing ($p = 1$), in which case it cannot synchronize with any other dynamics. At the opposite extreme ($p = 0$), the identity channel $\id_A$ paired with any pure state (or any non-maximally mixed state) is always non-semi-classical, and therefore synchronizes with every other non-semi-classical dynamics.
\ex

Theorem~\ref{thm:semi-classical-compat} and Corollary~\ref{cor:semi-classical-cases} show that semi-classical dynamics form a well-defined, operationally characterized class of dynamics that cannot exhibit quantum synchronization. In the next section, we adopt a resource-theoretic perspective in which semi-classical dynamics serve as the free objects, and show that every non-semi-classical qubit dynamics provides an operational advantage in a reference-assisted retrodiction game and can be certified from nine sequential global parity correlators.

\section{Resource-theoretic perspective and black-box certification}\label{sec:resource}

The equivalence established in Theorem~\ref{thm:semi-classical-compat} suggests a resource-theoretic view of quantum dynamics~\cite{CFS16,Chitambar_2019,Gour_2019} in which state-channel pairs $(\rho,\E) \in \D(A,A')$ serve as the objects of interest, and the semi-classical dynamics
\[
\D_{\mathrm{sc}}(A,A') = \bigl\{(\rho,\E) \in \D(A,A') \,\,|\,\, [\rho \otimes \mathds{1}_{A'},\,\J(\E)] = 0\bigr\}
\]
play the role of free objects, analogous to separable states in entanglement theory~\cite{We89}. Under this analogy, semi-classical dynamics are precisely those that cannot synchronize with any other dynamics, and parallel composition of two free dynamics remains free since Eq.~\eqref{eq:spacetime-factor} preserves Hermiticity of the spacetime state. We now ground this perspective operationally in two ways, first by showing that every non-semi-classical qubit dynamics provides a decoding advantage in a reference-assisted retrodiction game, and second by showing how an unknown black-box qubit dynamics can be certified as non-semi-classical from nine sequential global parity correlators.

\subsection{Reference-assisted retrodiction game}\label{subsec:retrodiction-game}

Consider the communication setting of Subsection~\ref{subsec:bit-encoding}, now formulated as a single-shot retrodiction game parameterized by a known reference dynamics $(\sigma,\F) \in \D(B,B')$ on a single qubit $B$. Alice selects a classical bit $x \in \{0,1\}$ uniformly at random and encodes it into a qubit $A$ via the ensemble $\mathcal{M}_x = \{\frac{1}{4},(\rho_\mu^{(x)},\E_{\sigma_\mu})\}_{\mu=0}^3$ defined by Eq.~\eqref{eq:alice-states}. Simultaneously, the independent reference qubit $B$ undergoes the known dynamics $(\sigma,\F)$. To guess Alice's hidden bit $x$ in a single run, Charlie selects a pair of non-identity Pauli observables $\sigma_k$ and $\sigma_l$ ($k,l \in \{1,2,3\}$) on $B$, performs the sequential global parity measurement of $\sigma_1 \otimes \sigma_k$ followed by $\sigma_2 \otimes \sigma_l$ on the parallel dynamics $(\rho_\mu^{(x)} \otimes \sigma,\,\E_{\sigma_\mu} \otimes \F)$, and outputs a guess $\hat{x} \in \{0,1\}$ based on the observed parity outcomes $(a,b) \in \{+1,-1\}^2$.

Let $p_{\mathrm{succ}}^{\star}(\sigma,\F)$ denote Charlie's optimal guessing probability maximized over all choices of $k,l \in \{1,2,3\}$ and all classical decoding rules mapping $(a,b)$ to $\hat{x}$. The following theorem establishes an exact correspondence between a non-trivial decoding advantage over random guessing and non-semi-classicality of $(\sigma,\F)$.

\bt\label{thm:retrodiction-game}
For any single-qubit reference dynamics $(\sigma,\F) \in \D(B,B')$, the optimal single-shot success probability in the reference-assisted retrodiction game is
\begin{equation}\label{eq:optimal-succ}
p_{\mathrm{succ}}^{\star}(\sigma,\F) = \frac{1}{2} + \frac{1}{2}\max_{k,l \in \{1,2,3\}}\Bigl\{\bigl|\operatorname{Im}\bigl(\mathcal{I}_B(\sigma_k,\sigma_l)\bigr)\bigr|\Bigr\} \, .
\end{equation}
Consequently, $(\sigma,\F)$ yields a non-trivial decoding advantage over random guessing, $p_{\mathrm{succ}}^{\star}(\sigma,\F) > \frac{1}{2}$, if and only if $(\sigma,\F)$ is non-semi-classical, i.e., $[\sigma \otimes \mathds{1}_{B'},\,\J(\F)] \neq 0$.
\et

A proof of Theorem~\ref{thm:retrodiction-game} appears in Appendix~\ref{app:retrodiction-proof}. This result establishes that every non-semi-classical qubit dynamics is operationally resourceful. In particular, deterministic decoding ($p_{\mathrm{succ}}^{\star}(\sigma,\F) = 1$) is achieved whenever $|\operatorname{Im}(\mathcal{I}_B(\sigma_k,\sigma_l))| = 1$ for some Pauli pair $(k,l)$, as in the protocol of Proposition~\ref{prop:comm-protocol}, whereas every semi-classical dynamics leaves Charlie no better off than random guessing.

\subsection{Black-box reconstruction and finite-sample certification}\label{subsec:black-box}

We now invert the perspective and treat the single-qubit dynamics $(\sigma,\F) \in \D(B,B')$ as an unknown black box, with neither the initial state $\sigma$ nor the channel $\F$ known in advance. To probe $(\sigma,\F)$ without varying the preparation of $B$ or performing full quantum process tomography~\cite{Chuang_1997,Poyatos_1997}, we pair $B$ in parallel with a known auxiliary qubit $A$ undergoing the fixed non-semi-classical dynamics $(\rho,\E) = (\dyad{0}{0},\,\id_A)$. In each run, the preparation $\sigma$ and channel $\F$ remain fixed, though the calibrated parity measurement between them generally alters the state entering $\F$.

From Example~\ref{ex:white-noise}, the auxiliary dynamics $(\dyad{0}{0},\,\id_A)$ satisfies $\langle \sigma_1,\sigma_2 \rangle_A = 0$ and $\operatorname{Im}(\mathcal{I}_A(\sigma_1,\sigma_2)) = -1$. Applying Proposition~\ref{prop:factorization} to the parallel dynamics $(\dyad{0}{0} \otimes \sigma,\,\id_A \otimes \F)$ therefore gives, for all $k,l \in \{1,2,3\}$,
\begin{equation}\label{eq:black-box-correlator}
c_{kl} \equiv \langle \sigma_1 \otimes \sigma_k,\,\sigma_2 \otimes \sigma_l \rangle_{AB} = \operatorname{Im}\bigl(\mathcal{I}_B(\sigma_k,\sigma_l)\bigr) \, .
\end{equation}
Thus the nine sequential global parity correlators $c_{kl}$ directly read out the nine imaginary temporal interferences of the unknown dynamics $(\sigma,\F)$. Substituting Eq.~\eqref{eq:black-box-correlator} into Eq.~\eqref{eq:single-qubit-commutator} reconstructs both the commutator and its Hilbert--Schmidt norm $\|X\|_2 = \sqrt{\mathrm{Tr}(X^{\dag}X)}$,
\begin{align}
\bigl[\sigma \otimes \mathds{1}_{B'},\,\J(\F)\bigr] &= \frac{i}{2}\sum_{k,l=1}^3 c_{kl}\,(\sigma_k \otimes \sigma_l) \, , \label{eq:comm-recon} \\
\bigl\|[\sigma \otimes \mathds{1}_{B'},\,\J(\F)]\bigr\|_2 &= \sqrt{\sum_{k,l=1}^3 c_{kl}^2} \, , \label{eq:hs-norm}
\end{align}
where Eq.~\eqref{eq:hs-norm} follows from the orthogonality relation $\mathrm{Tr}[(\sigma_k \otimes \sigma_l)(\sigma_{k'} \otimes \sigma_{l'})] = 4\,\delta_{kk'}\delta_{ll'}$. If active unitary rotations of $B$ prior to $\F$ are instead available, the same coefficients can also be extracted locally. In particular, writing $f_{kl}(\theta) = \mathrm{Tr}\bigl[\sigma_l\,\F(e^{-i\theta\sigma_k}\sigma\,e^{i\theta\sigma_k})\bigr]$ and using $\sigma_k^2 = \mathds{1}_B$ yields the parameter-shift identity $c_{kl} = \frac{1}{2}\bigl[f_{kl}(\pi/4) - f_{kl}(-\pi/4)\bigr]$. The parallel parity scheme thus avoids any active coherent control on $B$ alone.

In practice, each of the nine correlators $c_{kl}$ is estimated from $N$ independent runs of the sequential global parity circuit of Fig.~\ref{fig:luders-circuit} (with $\sigma_\alpha = \sigma_1$, $\sigma_\beta = \sigma_2$, $\sigma_\gamma = \sigma_k$, and $\sigma_\delta = \sigma_l$). Letting $s_{kl}^{(r)} = a_{kl}^{(r)} b_{kl}^{(r)} \in \{+1,-1\}$ denote the parity product recorded on run $r \in \{1,\dots,N\}$, we form the empirical correlators $\hat{c}_{kl} = \frac{1}{N}\sum_{r=1}^N s_{kl}^{(r)}$ and the empirical commutator
\[
\hat{C} = \frac{i}{2}\sum_{k,l=1}^3 \hat{c}_{kl}\,(\sigma_k \otimes \sigma_l) \, ,
\]
whose Hilbert--Schmidt norm is $\|\hat{C}\|_2 = \sqrt{\sum_{k,l=1}^3 \hat{c}_{kl}^2}$.

\bn\label{prop:finite-sample}
Let $(\sigma,\F) \in \D(B,B')$ be an unknown single-qubit dynamics paired in parallel with $(\dyad{0}{0},\,\id_A)$, and let $\hat{c}_{kl}$ ($k,l \in \{1,2,3\}$) be the empirical parity correlators obtained from $N$ independent runs per setting ($9N$ runs in total). For any failure probability $\delta \in (0,1)$, set
\[
\epsilon(N,\delta) = \sqrt{\frac{2}{N}\ln\!\Bigl(\frac{18}{\delta}\Bigr)} \, .
\]
Then, with probability at least $1 - \delta$, the following bounds hold simultaneously:
\begin{align}
\bigl|\hat{c}_{kl} - c_{kl}\bigr| &\le \epsilon(N,\delta) \qquad \forall\,k,l \in \{1,2,3\} \, , \label{eq:hoeffding-entry} \\
\bigl\|\hat{C} - [\sigma \otimes \mathds{1}_{B'},\,\J(\F)]\bigr\|_2 &\le 3\,\epsilon(N,\delta) \, . \label{eq:hoeffding-norm}
\end{align}
In particular, if either $\max_{k,l \in \{1,2,3\}}\{|\hat{c}_{kl}|\} > \epsilon(N,\delta)$ or $\|\hat{C}\|_2 > 3\,\epsilon(N,\delta)$, then $(\sigma,\F)$ is certified to be non-semi-classical with confidence at least $1 - \delta$, and its commutator norm satisfies
\[
\bigl\|[\sigma \otimes \mathds{1}_{B'},\,\J(\F)]\bigr\|_2 \ge \max\bigl\{0,\,\|\hat{C}\|_2 - 3\,\epsilon(N,\delta)\bigr\} \, .
\]
\en

\bprf
For each fixed pair $(k,l) \in \{1,2,3\}^2$, the outcomes $s_{kl}^{(1)},\dots,s_{kl}^{(N)}$ are independent random variables taking values in $[-1,1]$ with common mean $c_{kl}$. By Hoeffding's inequality~\cite{Hoeffding_1963},
\[
\Pr\bigl(|\hat{c}_{kl} - c_{kl}| > \epsilon\bigr) \le 2\exp\!\Bigl(-\frac{N\epsilon^2}{2}\Bigr)
\]
for every $\epsilon > 0$. Taking $\epsilon = \epsilon(N,\delta)$ makes the right-hand side equal to $\delta/9$, and a union bound over all nine pairs $(k,l) \in \{1,2,3\}^2$ implies that Eq.~\eqref{eq:hoeffding-entry} holds simultaneously for all $k,l$ with probability at least $1 - \delta$.

On this event, applying Eq.~\eqref{eq:hs-norm} to the difference $\hat{C} - [\sigma \otimes \mathds{1}_{B'},\,\J(\F)]$ yields
\[
\bigl\|\hat{C} - [\sigma \otimes \mathds{1}_{B'},\,\J(\F)]\bigr\|_2 = \sqrt{\sum_{k,l=1}^3 (\hat{c}_{kl} - c_{kl})^2} \le 3\,\epsilon(N,\delta) \, ,
\]
which proves Eq.~\eqref{eq:hoeffding-norm}. The reverse triangle inequality then gives $\|[\sigma \otimes \mathds{1}_{B'},\,\J(\F)]\|_2 \ge \|\hat{C}\|_2 - 3\,\epsilon(N,\delta)$. If either $\max_{k,l \in \{1,2,3\}}\{|\hat{c}_{kl}|\} > \epsilon(N,\delta)$ or $\|\hat{C}\|_2 > 3\,\epsilon(N,\delta)$, then at least one $c_{kl}$ is nonzero on the event~\eqref{eq:hoeffding-entry}, certifying $[\sigma \otimes \mathds{1}_{B'},\,\J(\F)] \neq 0$ with confidence at least $1 - \delta$.
\eprf

Proposition~\ref{prop:finite-sample} provides a direct experimental witness of non-semi-classicality that requires only a fixed unknown dynamics $(\sigma,\F)$ and nine sequential global parity settings, rather than preparing a tomographically complete set of input states on $B$. Moreover, if $\|[\sigma \otimes \mathds{1}_{B'},\,\J(\F)]\|_2 = \eta > 0$, then $\max_{k,l}|c_{kl}| \ge \eta/3$, so taking $N > 72\,\eta^{-2}\ln(18/\delta)$ runs per setting ensures $2\epsilon(N,\delta) < \eta/3$ and certifies non-semi-classicality with confidence at least $1 - \delta$.

\section{Implications for quantum contextuality}\label{sec-contextuality}

Quantum contextuality captures the impossibility of assigning preexisting, context-independent values to certain collections of observables in a manner consistent with quantum statistics~\cite{Kochen_1967,Budroni2022}. Here a \emph{context} is a set of compatible observables that can be measured jointly. A central operational challenge in testing contextuality is justifying why a shared observable $L$, belonging to distinct contexts $\{L,M,N\}$ and $\{L,l,\lambda\}$ for example, represents the same physical property across different contexts. If each context is measured in its own common eigenbasis, the outcome of $L$ is obtained by coarse-graining the outputs of two different apparatuses. As Bell noted~\cite{Bell_1966,Bell82}, a hidden-variable theory then has little \emph{a priori} reason to assign $L$ the same outcome in both contexts. Sequential tests~\cite{Kirchmair_2009,Budroni2022} address this objection by reusing the same measurement apparatus for $L$ in both sequences while varying only the other measurements.

This sequential realization of measurement contexts places us directly within the setting of quantum synchronization whenever the measured system is composite (such as a pair of qubits) and the contexts involve global product observables. For noiseless identity evolution, Corollary~\ref{cor:semi-classical-cases}~(i) implies that the two local dynamics synchronize whenever both local input states are non-maximally mixed. Crucially, our formalism also extends naturally to noisy channels acting between consecutive measurements~\cite{Budroni2022,Dutra_2026_PM}, allowing us to examine both the role of the L\"uders update rule~\cite{Lu06} and the impact of non-ideal intermediate dynamics on sequential contextuality.

\subsection{The Peres--Mermin square}\label{subsec-seq-pm}

The canonical example of state-independent quantum contextuality is the Peres--Mermin (PM) square~\cite{Peres_1990,Mermin_1990,Mermin_1993}. Consider a composite system $AB$ consisting of two qubits $A$ and $B$, together with the nine dichotomic ($\pm 1$) Pauli observables arranged in the $3 \times 3$ array
\begin{equation}\label{eq-pm-array}
\begin{bmatrix}
L & M & N \\
l & m & n \\
\lambda & \mu & \nu
\end{bmatrix}
=
\begin{bmatrix}
\sigma_3 \otimes \mathds{1} & \mathds{1} \otimes \sigma_3 & \sigma_3 \otimes \sigma_3 \\
\mathds{1} \otimes \sigma_1 & \sigma_1 \otimes \mathds{1} & \sigma_1 \otimes \sigma_1 \\
\sigma_3 \otimes \sigma_1 & \sigma_1 \otimes \sigma_3 & \sigma_2 \otimes \sigma_2
\end{bmatrix} \, .
\end{equation}
The three observables in each row and each column mutually commute and satisfy the operator identities $LMN = lmn = \lambda\mu\nu = Ll\lambda = Mm\mu = +\mathds{1}_{AB}$ and $Nn\nu = -\mathds{1}_{AB}$. Under any noncontextual hidden-variable (NCHV) model, each of the nine observables possesses a definite value in $\{-1,+1\}$ independently of the context. Since every observable belongs to one row and one column, flipping any single value reverses the sign of two context products, forcing an even number of negative products across the six contexts. Consequently, every NCHV model obeys the Cabello noncontextuality inequality~\cite{Cabello_2008}
\begin{equation}\label{eq-pm-nc-ineq}
\begin{split}
\langle \mathrm{PM} \rangle &\equiv \langle LMN \rangle + \langle lmn \rangle + \langle \lambda\mu\nu \rangle \\
&\quad + \langle Ll\lambda \rangle + \langle Mm\mu \rangle - \langle Nn\nu \rangle \le 4 \, ,
\end{split}
\end{equation}
whereas sequential quantum measurements yield $\langle \mathrm{PM} \rangle = 6$ for every two-qubit state whenever each observable is implemented by a coarse-grained, two-outcome L\"uders instrument interleaved with noiseless identity evolution $\id_A \otimes \id_B$. More precisely, measuring any observable $O$ in Eq.~\eqref{eq-pm-array} with outcome $a \in \{+1,-1\}$ updates a two-qubit state $\tau$ to the unnormalized post-measurement state $P_O^a \tau P_O^a$, where $P_O^a = \frac{1}{2}(\mathds{1}_{AB} + a O)$ is the rank-$2$ spectral projector onto the $a$-eigenspace of $O$. For the five global observables $N$, $n$, $\lambda$, $\mu$, and $\nu$, this coarse-grained instrument extracts only the joint parity of the two spins without resolving either spin individually, thereby preserving all coherences within each two-dimensional degenerate eigenspace.

This preservation of degenerate-eigenspace coherence is physically essential for violating the Cabello noncontextuality inequality~\eqref{eq-pm-nc-ineq} in a sequential experiment. When global parity observables are measured in sequence, as in the third row $\{\lambda,\mu,\nu\}$ and the third column $\{N,n,\nu\}$, each coarse-grained L\"uders instrument leaves the eigenspaces of the preceding commuting parity observables intact, allowing the sequential outcomes to satisfy the quantum product constraints $\langle \lambda\mu\nu \rangle = +1$ and $\langle Nn\nu \rangle = -1$. If one instead resolves the two spins separately in the second measurement of both triples (multiplying their classical outcomes), each pair of outcomes prepares a product state in which the two outcomes of $\nu$ are equally likely, destroying the inter-system coherences within the degenerate $\pm 1$ eigenspaces and collapsing both $\langle \lambda\mu\nu \rangle$ and $\langle Nn\nu \rangle$ to zero~\cite{Budroni2022}. Under such local implementations, $\langle \mathrm{PM} \rangle$ drops from $6$ to $4$ and the violation of Eq.~\eqref{eq-pm-nc-ineq} disappears entirely, whereas resolving the spins only in the final measurement leaves both product expectations unchanged.

In a sequential implementation on a two-qubit system $AB$, the six contexts of Eq.~\eqref{eq-pm-array} fall into two operationally distinct classes. In the first two rows and first two columns, two of the three observables act nontrivially on only a single subsystem, while only one observable is a product of two non-identity Pauli operators (a weight-$2$ Pauli observable). By contrast, the third row $\{\lambda, \mu, \nu\}$ and the third column $\{N, n, \nu\}$ consist entirely of weight-$2$ Pauli observables whose single-qubit factors anticommute, so that realizing these contexts via coarse-grained L\"uders instruments requires sequential global parity measurements. 

To see how synchronistic effects manifest in such contexts, consider an uncorrelated product initial state $\rho \otimes \sigma$ evolving under parallel identity dynamics $\id_A \otimes \id_B$ between sequential global parity measurements. For the first two measurements of the third row, $\lambda = \sigma_3 \otimes \sigma_1$ followed by $\mu = \sigma_1 \otimes \sigma_3$, Proposition~\ref{prop:factorization} yields
\begin{equation}\label{eq-pm-row3-sync}
\begin{split}
\langle \lambda, \mu \rangle_{AB}
&= \langle \sigma_3, \sigma_1 \rangle_A \langle \sigma_1, \sigma_3 \rangle_B \\
&\quad - \operatorname{Im}\bigl(\mathcal{I}_A(\sigma_3, \sigma_1)\bigr)\operatorname{Im}\bigl(\mathcal{I}_B(\sigma_1, \sigma_3)\bigr) \, .
\end{split}
\end{equation}
For any single-qubit states $\rho$ and $\sigma$ under identity evolution, the anticommutation relation $\{\sigma_3, \sigma_1\} = 0$ forces both local two-time correlators to vanish identically, so that $\langle \sigma_3, \sigma_1 \rangle_A = \langle \sigma_1, \sigma_3 \rangle_B = 0$. By evaluating the imaginary temporal interferences via $[\sigma_1,\sigma_3] = -2i\sigma_2$ we have
\begin{align*}
\operatorname{Im}\bigl(\mathcal{I}_A(\sigma_3,\sigma_1)\bigr) &= -\frac{i}{2}\mathrm{Tr}\bigl(\sigma_1[\sigma_3,\rho]\bigr) = -\mathrm{Tr}(\sigma_2 \rho) \, , \\
\operatorname{Im}\bigl(\mathcal{I}_B(\sigma_1,\sigma_3)\bigr) &= -\frac{i}{2}\mathrm{Tr}\bigl(\sigma_3[\sigma_1,\sigma]\bigr) = +\mathrm{Tr}(\sigma_2 \sigma) \, .
\end{align*}
Substituting these expressions into Eq.~\eqref{eq-pm-row3-sync} then yields
\begin{equation}\label{eq-pm-row3-result}
\langle \lambda, \mu \rangle_{AB} = \mathrm{Tr}(\sigma_2 \rho)\mathrm{Tr}(\sigma_2 \sigma) = \mathrm{Tr}\bigl[\nu(\rho \otimes \sigma)\bigr] \, ,
\end{equation}
and an analogous calculation for the first two entries in the third column yields
\begin{equation}\label{eq-pm-col3-result}
\langle N, n \rangle_{AB} = -\mathrm{Tr}(\sigma_2 \rho)\mathrm{Tr}(\sigma_2 \sigma) = -\mathrm{Tr}\bigl[\nu(\rho \otimes \sigma)\bigr] \, .
\end{equation}

Together with the vanishing of the local two-time correlators, Eqs.~\eqref{eq-pm-row3-sync}--\eqref{eq-pm-col3-result} show that for any uncorrelated product input $\rho \otimes \sigma$, the initial two-time correlations in the weight-$2$ contexts of the PM square are \emph{purely synchronistic}, arising exclusively from the product of imaginary temporal interferences. In particular, these two correlators are always opposite in sign, $\langle N, n \rangle_{AB} = -\langle \lambda, \mu \rangle_{AB}$, and reach perfect correlation or anti-correlation ($\pm 1$) whenever $\rho$ and $\sigma$ are eigenstates of $\sigma_2$, even though the corresponding local two-time correlators vanish identically. On product inputs with nonzero $\sigma_2$-polarization, this purely synchronistic coupling anchors the initial parity correlations of the PM square. Specifically, global L\"uders parity measurements couple the imaginary temporal interferences of the two subsystems to generate observable two-time correlations, whereas the full three-time product expectations remain independent of $\rho$ and $\sigma$.

\begin{remark}\label{rem-max-mixed-pm}
A subtle distinction arises when the initial state is maximally mixed, $\rho \otimes \sigma = \frac{1}{2}\mathds{1}_A \otimes \frac{1}{2}\mathds{1}_B$. In this case, Corollary~\ref{cor:semi-classical-cases}(i) implies that $(\frac{1}{2}\mathds{1}_A, \id_A)$ and $(\frac{1}{2}\mathds{1}_B, \id_B)$ are semi-classical and therefore unsynchronized prior to the first measurement, so Eqs.~\eqref{eq-pm-row3-result} and~\eqref{eq-pm-col3-result} both vanish. Nevertheless, the three-time expectation values $\langle \lambda \mu \nu \rangle = +1$ and $\langle N n \nu \rangle = -1$ still attain their extremal values. The reason is that the initial global L\"uders parity measurement of $\lambda$ projects $\frac{1}{2}\mathds{1}_A \otimes \frac{1}{2}\mathds{1}_B$ onto the rank-$2$ state $\frac{1}{2}P_\lambda^{\pm}$, which is a separable state with correlated spins. Measuring $\mu$ next with outcome $b$ projects it onto a joint eigenstate of $\lambda$ and $\mu$, fixing the final outcome of $\nu = \lambda\mu$ deterministically to $ab$ (and analogously to $-ab$ in the third column since $Nn = -\nu$). Thus neither initial synchronization nor entanglement after the first measurement is necessary to attain the extremal three-time correlations.
\end{remark}

\subsection{Non-trivial dynamics between measurements}\label{subsec-compat-axis}

In standard treatments of sequential contextuality~\cite{Budroni2022}, the evolution between consecutive measurements is implicitly fixed to the identity channel, under which pairwise commutativity of the observables within a context suffices to ensure that an earlier measurement exerts no causal influence on the outcome statistics of a later one. Once non-trivial dynamics are introduced between measurements, however, pairwise commutativity is no longer sufficient to prevent an earlier measurement from influencing subsequent outcomes or to sustain contextual correlations. Instead, the survival of those correlations also depends on how the intermediate channel interacts with the state. Specifically, for two dichotomic observables $O_1$ and $O_2$ separated by a channel $\Lambda$, inserting a non-selective L\"uders measurement of $O_1$ prior to $\Lambda$ leaves the outcome statistics of $O_2$ unchanged for every input state if and only if $[O_1,\,\Lambda^{\dag}(O_2)] = 0$, as follows by applying the non-selective L\"uders map of $O_1$ to $\Lambda^{\dag}(O_2)$.

Consider the sequential Peres--Mermin protocol on a product input $\rho \otimes \sigma \in \S(AB)$ in which a parallel channel $\Lambda = \E \otimes \F \in \CPTP(AB,AB)$ acts between the first and second measurements and again between the second and third measurements. In the weight-$2$ contexts $\{\lambda,\mu,\nu\}$ and $\{N,n,\nu\}$, the initial two-time correlations are governed by Eq.~\eqref{eq:factorization-law}, whose temporal interference term relies on the non-vanishing of both state--channel commutators $[\rho \otimes \mathds{1}_{A'},\,\J(\E)]$ and $[\sigma \otimes \mathds{1}_{B'},\,\J(\F)]$. By Theorem~\ref{thm:semi-classical-compat}, $[\rho \otimes \mathds{1}_{A'},\,\J(\E)] = 0$ holds if and only if $\E = \E \circ \mathcal{P}_\rho$, or equivalently, the intermediate channel $\E$ is compatible with the spectral measurement $\mathsf{P}_\rho$. Whenever this occurs, $\E$ erases all coherences between the distinct eigenspaces of $\rho$, rendering $(\rho,\E)$ semi-classical and forcing its imaginary temporal interference to vanish. By Corollary~\ref{cor:sync-factorization}, if either $(\rho,\E)$ or $(\sigma,\F)$ becomes semi-classical, synchronization disappears and the temporal interference term in Eq.~\eqref{eq:factorization-law} vanishes in both contexts (although the product of local two-time correlators need no longer vanish under general channels).

Across the full three-measurement sequences of the PM square, exceeding the ideal Cabello bound~\eqref{eq-pm-nc-ineq} requires $\Lambda = \E \otimes \F$ to preserve coherence within the degenerate $\pm 1$ eigenspaces of the weight-$2$ Pauli observables. To see this explicitly in the third row $\{\lambda,\mu,\nu\}$, note that the $+1$ eigenspace of $\lambda = \sigma_3 \otimes \sigma_1$ is spanned by $\{\ket{0}\ket{+},\,\ket{1}\ket{-}\}$, while the $-1$ eigenspace is spanned by $\{\ket{0}\ket{-},\,\ket{1}\ket{+}\}$. Within each eigenspace, the subsequent observable $\mu = \sigma_1 \otimes \sigma_3$ acts purely off-diagonally via $\mu\ket{0}\ket{+} = \ket{1}\ket{-}$ and $\mu\ket{0}\ket{-} = \ket{1}\ket{+}$, so that the joint eigenstates of $\lambda$, $\mu$, and $\nu = \sigma_2 \otimes \sigma_2$ are the entangled states $\frac{1}{\sqrt{2}}(\ket{0}\ket{+} \pm \ket{1}\ket{-})$ and $\frac{1}{\sqrt{2}}(\ket{0}\ket{-} \pm \ket{1}\ket{+})$. Under $\Lambda = \E \otimes \F$, the inter-system coherence within the $+1$ eigenspace evolves as
\[
(\E \otimes \F)\bigl(\dyad{0}{1} \otimes \dyad{+}{-}\bigr) = \E(\dyad{0}{1}) \otimes \F(\dyad{+}{-}) \, ,
\]
and analogously within the $-1$ eigenspace. Whenever $\E \otimes \F$ attenuates these coherences, the three-time expectation values $\langle \lambda\mu\nu \rangle_{\Lambda}$ and $\langle Nn\nu \rangle_{\Lambda}$ are suppressed. In particular, we say that a single-qubit channel $\E$ is \emph{$\sigma_k$-classical} ($k \in \{1,2,3\}$) if $\E = \mathcal{P}_k \circ \E \circ \mathcal{P}_k$, meaning that $\E$ both erases input coherences in the $\sigma_k$-eigenbasis and maps every input to a state diagonal in that basis. As the following proposition shows, if either local channel is $\sigma_k$-classical for any Pauli axis, the sequential PM expression cannot exceed $4$ regardless of the input state or measurement order.

\bn\label{prop:pm-dephasing-nogo}
Consider a sequential implementation of the PM square~\eqref{eq-pm-array} on an arbitrary two-qubit state $\tau \in \S(AB)$, with the same parallel channel $\Lambda = \E \otimes \F \in \CPTP(AB,AB)$ acting between the first and second measurements and between the second and third measurements. If either $\E$ or $\F$ is $\sigma_k$-classical for some $k \in \{1,2,3\}$, then for any measurement ordering within each context,
\[
\langle \lambda\mu\nu \rangle_{\Lambda} = \langle Nn\nu \rangle_{\Lambda} = 0 \, ,
\]
and consequently $\langle \mathrm{PM} \rangle_{\Lambda} \le 4$.
\en

\bprf
By symmetry between $A$ and $B$, assume $\E$ is $\sigma_k$-classical for some $k \in \{1,2,3\}$, so that $\E = \mathcal{P}_k \circ \E \circ \mathcal{P}_k$. Let $(O_1,O_2,O_3)$ be any permutation of the observables in $\{\lambda,\mu,\nu\}$ or $\{N,n,\nu\}$. Summing $abc\,\mathrm{Tr}[P_{O_3}^c \Lambda(P_{O_2}^b \Lambda(P_{O_1}^a \tau P_{O_1}^a) P_{O_2}^b)]$ over $a,b,c \in \{+1,-1\}$ yields
\be \label{eq-seq-three-time}
\langle O_1, O_2, O_3 \rangle_{\Lambda}
= \frac{1}{4}\mathrm{Tr}\!\Bigl[O_3\,\Lambda\Bigl(\bigl\{O_2,\,\Lambda(\{O_1,\tau\})\bigr\}\Bigr)\Bigr] \, .
\ee
Notice that the $A$-factors of $O_1$, $O_2$, and $O_3$ form a permutation of $\{\sigma_1,\sigma_2,\sigma_3\}$. We consider two cases for the $A$-factor $\sigma_j$ of $O_3$.

If $j \neq k$, then $\mathcal{P}_k(\sigma_j) = 0$. Since $\mathcal{P}_k$ is self-adjoint with respect to the Hilbert--Schmidt inner product, $\E^{\dag}(\sigma_j) = \mathcal{P}_k(\E^{\dag}(\mathcal{P}_k(\sigma_j))) = 0$, which implies $\Lambda^{\dag}(O_3) = 0$ and hence $\langle O_1, O_2, O_3 \rangle_{\Lambda} = 0$.

If $j = k$, then the $A$-factor of $O_2$ is $\sigma_m$ for some $m \neq k$, so we may write $O_2 = \sigma_m \otimes B'$ with $B' \in \{\sigma_1,\sigma_2,\sigma_3\}$. Since $\E = \mathcal{P}_k \circ \E$, the output $\Lambda(\{O_1,\tau\})$ has the form $\mathds{1}_A \otimes B_0 + \sigma_k \otimes B_k$ for some $B_0, B_k \in \L(\H_B)$. Using $\sigma_m \sigma_k = -\sigma_k \sigma_m = i\epsilon_{mk\ell}\sigma_\ell$ (where $\ell \neq k,m$), we obtain
\begin{align*}
\bigl\{O_2,\,\Lambda(\{O_1,\tau\})\bigr\}
&= \sigma_m \otimes \{B', B_0\} \\
&\quad + i\epsilon_{mk\ell}\,\sigma_\ell \otimes [B', B_k] \, .
\end{align*}
Since $\mathcal{P}_k(\sigma_m) = \mathcal{P}_k(\sigma_\ell) = 0$ and $\E = \E \circ \mathcal{P}_k$, applying $\Lambda = \E \otimes \F$ annihilates $\{O_2, \Lambda(\{O_1,\tau\})\}$ identically, giving $\langle O_1, O_2, O_3 \rangle_{\Lambda} = 0$.

Thus $\langle \lambda\mu\nu \rangle_{\Lambda} = \langle Nn\nu \rangle_{\Lambda} = 0$ in all cases. Since each of the remaining four contexts in Eq.~\eqref{eq-pm-nc-ineq} has expectation value bounded in magnitude by $1$, it follows that $\langle \mathrm{PM} \rangle_{\Lambda} \le 4$.
\eprf

\subsection{Noisy evolution, commutator thresholds, and the contextual fraction}\label{subsec-dynamical-pm}

Proposition~\ref{prop:pm-dephasing-nogo} establishes a qualitative no-go result when local dephasing completely erases coherence along a Pauli axis. To quantify how much dynamical coherence is required for the sequential PM expression to exceed the ideal Cabello bound under partial noise, consider independent local depolarizing channels $\Lambda = \E_p \otimes \E_p$ acting between consecutive measurements, where $\E_p$ is the single-qubit depolarizing channel of Example~\ref{ex:depolarizing},
\begin{equation}
\E_p(X) = \eta X + (1 - \eta)\mathrm{Tr}(X)\frac{\mathds{1}}{2} \, ,
\end{equation}
with visibility parameter $\eta = 1 - p \in [0,1]$. For any three-measurement context $(O_1, O_2, O_3)$ of commuting Pauli observables with $O_1 O_2 O_3 = s\,\mathds{1}_{AB}$ ($s \in \{+1,-1\}$) performed sequentially on an arbitrary two-qubit state $\tau \in \S(AB)$, let $w_k \in \{1,2\}$ denote the Pauli weight of $O_k$ (the number of non-identity single-qubit tensor factors), so that $\Lambda(O_k) = \eta^{w_k} O_k$. Using the three-time expectation formula~\eqref{eq-seq-three-time}, self-adjointness of $\Lambda$ with respect to the Hilbert--Schmidt inner product, and the anticommutator identity $\{O_3, O_2\} = 2s O_1$, we obtain
\begin{equation}\label{eq-weight-formula}
\begin{split}
\langle O_1, O_2, O_3 \rangle_{\Lambda}
&= \frac{1}{4}\mathrm{Tr}\!\Bigl[\bigl\{\Lambda(O_3), O_2\bigr\}\,\Lambda(\{O_1,\tau\})\Bigr] \\
&= \frac{s}{2}\eta^{w_3}\mathrm{Tr}\bigl[\Lambda(O_1)\{O_1,\tau\}\bigr]
= s\,\eta^{w_1 + w_3} \, ,
\end{split}
\end{equation}
independently of $\tau$. Notably, the attenuation depends only on the weights of the first and final observables in the sequence.

Evaluating Eq.~\eqref{eq-weight-formula} in the canonical row-and-column order $(L,M,N)$, $(l,m,n)$, $(L,l,\lambda)$, $(M,m,\mu)$, $(\lambda,\mu,\nu)$, and $(N,n,\nu)$ gives $w_1 + w_3 = 3$ for the four mixed contexts and $w_1 + w_3 = 4$ for the two purely nonlocal contexts, yielding the state-independent dynamical PM value
\begin{equation}\label{eq-dynamical-pm-val}
\langle \mathrm{PM} \rangle_{\Lambda} = 4\eta^3 + 2\eta^4 \, .
\end{equation}
Exceeding the ideal noncontextual bound $\langle \mathrm{PM} \rangle \le 4$ therefore requires $2\eta^3 + \eta^4 > 2$, which holds if and only if
\begin{equation}\label{eq-eta-threshold}
\eta > \eta_c \approx 0.8850 \qquad (p < p_c \approx 0.1150) \, .
\end{equation}
If one instead orders the four mixed contexts with the weight-$2$ parity observable measured second, namely $(L,N,M)$, $(l,n,m)$, $(L,\lambda,l)$, and $(M,\mu,m)$, then $w_1 + w_3 = 2$ for those four contexts while the two purely global contexts remain invariant at $\pm \eta^4$, improving Eq.~\eqref{eq-dynamical-pm-val} to $4\eta^2 + 2\eta^4$ and lowering the threshold to $\eta > \sqrt{\sqrt{3} - 1} \approx 0.8556$.

For isotropic depolarizing noise, these visibility thresholds translate directly into bounds on the state--channel commutator norm. Writing a single-qubit calibration state as $\rho = \frac{1}{2}(\mathds{1}_A + \vec{r}\cdot\vec{\sigma})$ with Bloch radius $r = \|\vec{r}\| \in [0,1]$, Eq.~\eqref{eq:hs-norm} (or direct evaluation using $\J(\E_p) = \eta\,{\tt SWAP} + (1-\eta)\frac{1}{2}\mathds{1}_A \otimes \mathds{1}_{A'}$) yields
\begin{equation}\label{eq-depol-comm-norm}
\bigl\|[\rho \otimes \mathds{1}_{A'},\,\J(\E_p)]\bigr\|_2 = \sqrt{2}\,\eta\,r \, .
\end{equation}
On any pure calibration state ($r = 1$), exceeding the ideal bound of $4$ in the canonical ordering is therefore equivalent to
\begin{equation}\label{eq-comm-threshold}
\bigl\|[\rho \otimes \mathds{1}_{A'},\,\J(\E_p)]\bigr\|_2 > \sqrt{2}\,\eta_c \approx 1.2516
\end{equation}
(or $> \sqrt{2(\sqrt{3}-1)} \approx 1.2100$ when the mixed contexts place their parity observable second), compared to the maximum value $\sqrt{2} \approx 1.4142$ attained by unitary channels on pure states.

Measurement ordering also affects the single-observable marginals under noise~\cite{Budroni2022,Guhne_2010}. In the canonical ordering, for instance, $N$ has expectation value $\mathrm{Tr}(N\tau)$ when measured first in its column and $\eta^4\mathrm{Tr}(N\tau)$ when measured last in its row. A strict noncontextuality test requires every shared observable to have identical marginal statistics in both of its contexts. To ensure that every observable is measured at the same time step across its two contexts~\cite{Budroni2022}, consider measuring the rows and columns of Eq.~\eqref{eq-pm-array} in the fixed-time orders
\begin{equation}\label{eq-pm-order}
\begin{array}{ccc}
(N,L,M), & (m,n,l), & (\lambda,\mu,\nu),\\
(\lambda,L,l), & (m,\mu,M), & (N,n,\nu).
\end{array}
\end{equation}
Under $\Lambda = \E_p \otimes \E_p$, the mean of any weight-$w$ observable $O$ measured at time $j \in \{1,2,3\}$ is $\eta^{w(j-1)}\mathrm{Tr}(O\tau)$ in both contexts, since the preceding non-selective L\"uders measurements leave $O$ invariant. Equation~\eqref{eq-weight-formula} now gives $\langle \mathrm{PM} \rangle_{\Lambda} = 2\eta^2 + 2\eta^3 + 2\eta^4$, which exceeds $4$ for $\eta > 0.8718$ (corresponding to commutator norm $> 1.2329$ on a pure calibration state). This ordering is optimal among all fixed-time orderings, since at most one of $N, n$ and one of $\lambda, \mu$ can be placed at the second time step.

The fixed-time ordering~\eqref{eq-pm-order} also reveals a direct operational link between the PM square and Charlie's bit-decoding protocol of Proposition~\ref{prop:comm-protocol}, whose two parity measurements $\sigma_1 \otimes \sigma_3$ and $\sigma_2 \otimes \sigma_2$ are literally the final two measurements $\mu$ and $\nu$ of the third row. To see how local noise affects both tasks simultaneously, suppose the first measurement interval is noiseless while a fixed single-qubit channel $\mathcal{G}$ acts on qubit $A$ alone during the second interval of all six contexts, immediately prior to the final readout. In the four mixed contexts of Eq.~\eqref{eq-pm-order}, the final observable ($M$ or $l$) acts solely on qubit $B$, leaving all four mixed contexts completely unaffected by $\mathcal{G}$. Any suppression of contextuality is therefore concentrated in the two global parity contexts $(\lambda,\mu,\nu)$ and $(N,n,\nu)$.

In both Charlie's decoding protocol (where averaging over Alice's hidden Pauli channels retains only the $\sigma_2$-component of the signal) and the two global PM contexts (whose final measurement is $\nu = \sigma_2 \otimes \sigma_2$), the relevant signal entering $\mathcal{G}$ on qubit $A$ resides along the $\sigma_2$-axis. Consequently, both Charlie's decoding advantage and the noisy PM square depend solely on how well $\mathcal{G}$ preserves the distinguishability between the two $\sigma_2$ eigenstates on $A$, as quantified by the trace distance
\begin{equation}\label{eq-pm-distance}
d = \frac{1}{2}\|\mathcal{G}(\sigma_2)\|_1 = \sqrt{\sum_{j=1}^3 c_{1j}^2} \, ,
\end{equation}
where $c_{1j} = -\frac{1}{2}\mathrm{Tr}[\sigma_j\,\mathcal{G}(\sigma_2)]$ are three of the black-box parity correlators~\eqref{eq:black-box-correlator} evaluated on $(\dyad{0}{0},\mathcal{G})$. Since $\mathcal{G}(\sigma_2)$ is Hermitian and traceless, a single fixed unitary rotation $U$ on $A$ aligns it back along the $\sigma_2$-axis so that $U\mathcal{G}(\sigma_2)U^{\dag} = d\,\sigma_2$, independently of the input state and context. Replacing the final $\sigma_2$ readout on $A$ by $U^{\dag}\sigma_2 U$ across both global contexts aligns the readout with the surviving signal while keeping all nine single-observable marginals context-independent.

For any input state $\tau \in \S(AB)$, let $e_\tau = \{p_C^{(\tau)}\}_{C \in \mathcal{C}}$ denote the collection of six joint outcome probability distributions on $\{+1,-1\}^3$, one for each row and each column $C \in \mathcal{C}$ in the fixed-time ordering~\eqref{eq-pm-order} with the aligned final readout on $A$. Since any two distinct contexts of the PM square share at most one observable, the context-independence of all nine single-observable marginals ensures that $e_\tau$ satisfies the no-disturbance condition, namely that any two overlapping contexts induce the same marginal distribution on their shared observable. Following Ref.~\cite{Abramsky_2017}, we refer to any such no-disturbance family of six context distributions on $\mathcal{C}$ as an \emph{empirical model}. An empirical model is \emph{noncontextual} if its six context distributions arise as the marginals of a single joint probability distribution on $\{+1,-1\}^9$ assigned to all nine observables at their fixed measurement times. To quantify how strongly $e_\tau$ departs from noncontextuality, consider all contextwise convex decompositions of the form
\[
e_\tau = q\,e^{\mathrm{NC}} + (1 - q)\,e' \, ,
\]
where $q \in [0,1]$, $e^{\mathrm{NC}}$ is a noncontextual empirical model, and $e'$ is any empirical model on $\mathcal{C}$~\cite{Abramsky_2017,Budroni2022}. Letting $q_{\max}$ denote the largest weight $q$ achievable over all such decompositions, the \emph{contextual fraction} of $e_\tau$ is defined as $\mathrm{CF}(e_\tau) = 1 - q_{\max} \in [0,1]$. In particular, $\mathrm{CF}(e_\tau) = 0$ if and only if $e_\tau$ is noncontextual, whereas $\mathrm{CF}(e_\tau) = 1$ signifies maximal contextuality, where no nonzero fraction of the statistics can be accounted for noncontextually.

Similarly, in the decoding protocol of Proposition~\ref{prop:comm-protocol} for a uniformly random bit $x$ with the same channel $\mathcal{G}$ acting on $A$ after Alice's Pauli channel, let $p_{\mathrm{par}}$ and $p_{\mathrm{loc}}$ denote the optimal guessing probabilities achieved using Charlie's initial parity measurement and an arbitrary initial single-qubit L\"uders measurement, respectively, allowing any adaptive final measurement in both cases. The following result links the two tasks quantitatively.

\bn\label{prop:pm-decoding}
For any single-qubit channel $\mathcal{G}$, the empirical model $e_\tau$ and the optimal decoding probabilities $p_{\mathrm{par}}$ and $p_{\mathrm{loc}}$ satisfy
\begin{equation}\label{eq-pm-gain}
\min_{\tau\in\S(AB)}\mathrm{CF}(e_\tau) = 4(p_{\mathrm{par}} - p_{\mathrm{loc}}) = d \, ,
\end{equation}
where $d = \frac{1}{2}\|\mathcal{G}(\sigma_2)\|_1$ is the trace distance of Eq.~\eqref{eq-pm-distance}, and the minimum is attained at $\tau = \frac{1}{4}\mathds{1}_{AB}$.
\en

A proof of Proposition~\ref{prop:pm-decoding} appears in Appendix~\ref{app:pm-decoding-proof}. Proposition~\ref{prop:pm-decoding} also highlights an important subtlety for anisotropic noise. Complete dephasing of qubit $A$ along either $\sigma_1$ or $\sigma_2$ destroys all spatial entanglement before readout and produces the same unit commutator norm on $\dyad{0}{0}$ by Eq.~\eqref{eq:hs-norm}. Yet dephasing along $\sigma_1$ erases the $\sigma_2$-component entirely ($d = 0$, giving $\langle \mathrm{PM} \rangle = 4$), whereas dephasing along $\sigma_2$ leaves it completely intact ($d = 1$, preserving $\langle \mathrm{PM} \rangle = 6$). As such, while the commutator norm calibrates isotropic depolarizing noise cleanly via Eq.~\eqref{eq-comm-threshold}, for general channels the survival of sequential contextuality depends on which spin axis the noise preserves.

Finally, taking the minimum over $\tau$ in Eq.~\eqref{eq-pm-gain} isolates the state-independent contribution guaranteed for every input. If both input spins are instead polarized along $+\sigma_2$, Eqs.~\eqref{eq-pm-row3-result} and~\eqref{eq-pm-col3-result} already enforce opposite products $\lambda\mu = +1$ and $Nn = -1$ prior to the action of $\mathcal{G}$, which contradicts the identity $\lambda\mu = Nn$ forced by the four noiseless mixed contexts and yields unit contextual fraction even at $d = 0$.

Taken together, the results of this section illuminate how the coarse-grained L\"uders update rule and noisy intermediate channels shape sequential tests of contextuality~\cite{Budroni2022}. Within the weight-$2$ contexts of the PM square, the L\"uders parity instrument preserves inter-system coherences across degenerate eigenspaces and, on product inputs, couples the imaginary temporal interferences of parallel subsystems into observable two-time correlations. Under non-ideal intermediate dynamics, Proposition~\ref{prop:pm-dephasing-nogo}, Eq.~\eqref{eq-comm-threshold}, and Proposition~\ref{prop:pm-decoding} show quantitatively how the noise channel's capacity to preserve the relevant dynamical coherence governs both state-independent contextuality and Charlie's synchronization-assisted decoding advantage.

\section{Discussion}\label{sec:discussion}

In this work, we have identified and analyzed a new class of synchronistic quantum correlations between non-interacting open quantum systems running in parallel. Although originally formulated through the failure of parallel factorization for pseudo-density operators, the capacity to synchronize reduces to an intrinsic property of each individual dynamics, governed by the non-vanishing of the state--channel commutator $[\rho \otimes \mathds{1}_{A'},\,\J(\E)]$ and operationally equivalent to incompatibility between the channel and the initial state's spectral measurement. In multi-qubit systems, these correlations are activated by coarse-grained global L\"uders parity measurements. By extracting less information than separate local spin measurements, such global probes couple the imaginary temporal interferences of independent dynamics without direct physical interaction, turning local sequential white noise into perfect global correlation. On a fixed product input, twice the average entanglement negativity generated by the initial parity measurement bounds the largest departure from factorization, with equality for isometric channels.

From an information-processing standpoint, synchronistic correlations act as a communication resource, enabling locally invisible bit encoding with deterministic single-shot decoding via a synchronized reference and a single ancillary qubit, strictly outperforming every passive single-qubit L\"uders measurement. More broadly, our framework establishes every non-semi-classical qubit dynamics as operationally useful for reference-assisted retrodiction and finite-sample black-box certification. The same perspective also illuminates the role of the L\"uders update rule and noisy intermediate dynamics in sequential tests of contextuality, showing that the initial two-time correlations in the global parity contexts of the Peres--Mermin square are purely synchronistic on product inputs. Under parallel depolarizing noise, exceeding the ideal Cabello bound imposes a sharp threshold on the state--channel commutator norm for any pure calibration state. Moreover, for a fixed-time measurement ordering subject to local readout noise before the final measurement, the distinguishability preserved by the channel fixes both Charlie's decoding advantage over the optimal passive single-qubit L\"uders measurement and the minimum contextual fraction guaranteed across all input states.

Several natural avenues remain open for future investigation. Most directly, developing the resource-theoretic perspective outlined here into a complete framework for non-semi-classical dynamics will require characterizing physically motivated classes of free operations preserving $\D_{\mathrm{sc}}(A,A')$, together with faithful resource monotones and operational conversion protocols. Extending global parity activation, black-box certification, and dynamical contextuality analyses to higher-dimensional systems and multi-time processes would further clarify how synchronistic correlations scale with dimension and temporal depth. Finally, given the direct link between spacetime states and Kirkwood--Dirac quasiprobabilities~\cite{Lostaglio_2023,Arvidsson_Shukur_2024}, it would be natural to explore how synchronistic effects manifest in quantum metrology, Leggett--Garg tests, and work statistics in driven open systems.

\emph{Acknowledgments.---} J.F. is supported by the National Natural Science Foundation of China (W2632013), and by the Hainan Provincial Natural Science Foundation of China (126MS0010). W.Y. is supported by National Natural Science Foundation of China (62475062), and the Humboldt Research Fellowship Programme for Experienced Researchers (CHN-1218456-HFST-E).

\emph{AI usage declaration.---} During the preparation of this manuscript, the authors used Google Gemini Neon 4 and OpenAI's ChatGPT (6 Astra) for literature search, as an interactive tool for the exploration of analytical methods and mathematical derivations, and as a writing assistant. The authors rigorously reviewed and edited all generated text and assume full responsibility for the content and technical accuracy of this work.

\emph{Data availability.---} All results reported in this work are analytical. The derivations are given in the text and appendices.

\appendix

\section{Proof of Proposition~\ref{prop:negativity-bound}}\label{app:negativity-proof}

\bprf
Set $C_A = P_\alpha^+ \rho P_\alpha^-$ and $C_B = P_\gamma^+ \sigma P_\gamma^-$. Expanding $p_a \tau_a = P_{\alpha\gamma}^a(\rho \otimes \sigma)P_{\alpha\gamma}^a$ using $P_{\alpha\gamma}^a = P_\alpha^+ \otimes P_\gamma^a + P_\alpha^- \otimes P_\gamma^{-a}$ decomposes $p_a \tau_a$ into a positive semidefinite diagonal part
\[
D_a = P_\alpha^+ \rho P_\alpha^+ \otimes P_\gamma^a \sigma P_\gamma^a + P_\alpha^- \rho P_\alpha^- \otimes P_\gamma^{-a} \sigma P_\gamma^{-a}
\]
of trace $p_a$, together with the off-diagonal coherence $C_A \otimes C_{B,a} + C_A^{\dag} \otimes C_{B,a}^{\dag}$, where $C_{B,+} = C_B$ and $C_{B,-} = C_B^{\dag}$. Taking the partial transpose $T_B$ on $B$ in an orthonormal eigenbasis of $\sigma_\gamma$ leaves $P_\gamma^{\pm}$ invariant, so $D_a^{T_B}$ remains positive semidefinite inside the parity-$a$ eigenspace with $\|D_a^{T_B}\|_1 = \mathrm{Tr}(D_a^{T_B}) = p_a$. Meanwhile, since $(P_\gamma^a \sigma P_\gamma^{-a})^{T_B} = P_\gamma^{-a}\sigma^{T_B}P_\gamma^a$, the partially transposed off-diagonal term
\[
X_a = C_A \otimes C_{B,a}^{T_B} + C_A^{\dag} \otimes (C_{B,a}^{T_B})^{\dag}
\]
is supported entirely within the orthogonal parity-$(-a)$ eigenspace. Moreover, its two summands map between the mutually orthogonal subspaces $\operatorname{ran}(P_\alpha^- \otimes P_\gamma^a)$ and $\operatorname{ran}(P_\alpha^+ \otimes P_\gamma^{-a})$, so they have orthogonal supports and ranges. Using invariance of the trace norm under transposition and adjoints, we obtain
\[
\|X_a\|_1 = 2\|C_A \otimes C_{B,a}^{T_B}\|_1 = 2\|C_A\|_1\|C_B\|_1 \, .
\]
Because $D_a^{T_B}$ and $X_a$ act on orthogonal eigenspaces,
\[
\|(p_a\tau_a)^{T_B}\|_1 = \|D_a^{T_B}\|_1 + \|X_a\|_1 = p_a + 2\|C_A\|_1\|C_B\|_1 \, .
\]
When $p_a > 0$, dividing by $p_a$ yields $p_a\mathcal{N}(\tau_a) = \|C_A\|_1\|C_B\|_1$; when $p_a = 0$, positivity of $p_a\tau_a$ forces $p_a\tau_a = 0$ and hence $\|C_A\|_1\|C_B\|_1 = 0$, so the identity still holds. Summing over $a \in \{+1,-1\}$ gives $\overline{\mathcal{N}} = 2\|C_A\|_1\|C_B\|_1$.

On the other hand, expanding $M$ and $N$ in the Pauli basis (noting that identity terms vanish by Proposition~\ref{prop:interference-commutator}) and applying linearity to Eq.~\eqref{eq:factorization-law} yields
\[
\Delta(M,N) = -\mathrm{Tr}\bigl[M\,\E(H_A)\bigr]\,\mathrm{Tr}\bigl[N\,\F(H_B)\bigr] \, ,
\]
where $H_A = (C_A - C_A^{\dag})/i$ and $H_B = (C_B - C_B^{\dag})/i$ are Hermitian. For any dichotomic ($\pm 1$) observable $M$, we have $|\mathrm{Tr}[M\,\E(H_A)]| \le \|\E(H_A)\|_1$, with equality attained by choosing $M$ diagonal in an eigenbasis of $\E(H_A)$ with eigenvalues matching the signs of the eigenvalues of $\E(H_A)$ (and $\pm 1$ arbitrarily on its kernel); the analogous statement holds for $N$ and $\F(H_B)$. Hence
\[
\max_{M,N}\,|\Delta(M,N)| = \|\E(H_A)\|_1\|\F(H_B)\|_1 \, .
\]
Because $C_A$ and $C_A^{\dag}$ have orthogonal supports and ranges, $\|H_A\|_1 = \|C_A - C_A^{\dag}\|_1 = 2\|C_A\|_1$, and similarly $\|H_B\|_1 = 2\|C_B\|_1$. Trace-norm contractivity under quantum channels therefore gives
\[
\max_{M,N}\,|\Delta(M,N)| \le \|H_A\|_1\|H_B\|_1 = 4\|C_A\|_1\|C_B\|_1 = 2\overline{\mathcal{N}} \, ,
\]
establishing Eq.~\eqref{eq:negativity-bound}. Finally, whenever $\E$ and $\F$ are isometric channels, they preserve the trace norm, saturating the bound.
\eprf

\section{Proof of Proposition~\ref{prop:comm-protocol} and single-qubit decoding bound}\label{app:comm-proof}

Throughout this appendix we work in the setting of Proposition~\ref{prop:comm-protocol}, where Alice encodes a bit $x \in \{0,1\}$ into the uniform ensemble $\mathcal{M}_x = \{\frac{1}{4},(\rho_\mu^{(x)},\E_{\sigma_\mu})\}_{\mu=0}^3$ on $(A,A')$ with $\rho_\mu^{(x)} = \frac{1}{2}\bigl(\mathds{1}_A + (-1)^{x+\mu}\sigma_3\bigr)$ as in Eq.~\eqref{eq:alice-states}.

\subsection{Proof of Proposition~\ref{prop:comm-protocol} and ensemble-averaged spacetime state}

\bprf
\emph{(i).} Because $\sum_{\mu=0}^3 (-1)^\mu = 0$, the ensemble-averaged initial state is
\begin{align*}
\frac{1}{4}\sum_{\mu=0}^3 \rho_\mu^{(x)}
&= \frac{1}{2}\mathds{1}_A + \frac{(-1)^x}{8}\left(\sum_{\mu=0}^3 (-1)^\mu\right)\sigma_3 \\
&= \frac{1}{2}\mathds{1}_A \, .
\end{align*}
For the final state, note that $\E_{\sigma_\mu}(\sigma_3) = +\sigma_3$ for $\mu \in \{0,3\}$ and $\E_{\sigma_\mu}(\sigma_3) = -\sigma_3$ for $\mu \in \{1,2\}$, so the signed factors $(-1)^\mu \E_{\sigma_\mu}(\sigma_3)$ equal $+\sigma_3$ for $\mu \in \{0,1\}$ and $-\sigma_3$ for $\mu \in \{2,3\}$. Summing over $\mu$ cancels the $\sigma_3$-term and yields
\begin{align*}
&\frac{1}{4}\sum_{\mu=0}^3 \E_{\sigma_\mu}(\rho_\mu^{(x)}) \\
&\quad = \frac{1}{2}\mathds{1}_{A'} + \frac{(-1)^x}{8}\sum_{\mu=0}^3 (-1)^\mu \E_{\sigma_\mu}(\sigma_3)= \frac{1}{2}\mathds{1}_{A'} \, .
\end{align*}

Now fix any pair of Pauli observables $\sigma_i$ and $\sigma_j$ ($i,j \in \{1,2,3\}$). As a binary distribution on $\{+1,-1\}^2$, the ensemble-averaged outcome distribution $p_A^{(x)}(a,b)$ is uniquely determined by its marginal expectations $\langle a \rangle_A^{(x)}$, $\langle b \rangle_A^{(x)}$ and product expectation $\langle ab \rangle_A^{(x)} = \langle \sigma_i,\sigma_j \rangle_A^{(x)}$. Since the ensemble-averaged initial state is $\frac{1}{2}\mathds{1}_A$, we immediately have $\langle a \rangle_A^{(x)} = \mathrm{Tr}(\frac{1}{2}\sigma_i) = 0$. For the final marginal, the non-selective L\"uders map $\mathcal{P}_i(\tau) = \frac{1}{2}(\tau + \sigma_i \tau \sigma_i)$ yields $\mathcal{P}_i(\rho_\mu^{(x)}) = \frac{1}{2}\mathds{1}_A$ for $i \in \{1,2\}$ (since $\sigma_i \sigma_3 \sigma_i = -\sigma_3$) and $\mathcal{P}_3(\rho_\mu^{(x)}) = \rho_\mu^{(x)}$ for $i = 3$. In all three cases, applying $\E_{\sigma_\mu}$ and averaging uniformly over $\mu$ produces $\frac{1}{2}\mathds{1}_{A'}$, giving $\langle b \rangle_A^{(x)} = 0$. For the two-time expectation value, using $P_i^+ \rho_\mu^{(x)} P_i^+ - P_i^- \rho_\mu^{(x)} P_i^- = \frac{1}{2}\{\sigma_i,\rho_\mu^{(x)}\} = \frac{1}{2}\sigma_i + \frac{1}{2}(-1)^{x+\mu}\delta_{i3}\mathds{1}_A$, we obtain
\begin{align*}
&\langle \sigma_i,\sigma_j \rangle_A^{(x)} \\
&\quad = \frac{1}{8}\sum_{\mu=0}^3 \mathrm{Tr}\bigl[\sigma_j\,\E_{\sigma_\mu}(\sigma_i)\bigr] \\
&\qquad + \frac{(-1)^x}{8}\delta_{i3}\left(\sum_{\mu=0}^3 (-1)^\mu\right)\mathrm{Tr}(\sigma_j) = 0 \, ,
\end{align*}
where the first sum vanishes because each traceless Pauli matrix $\sigma_i$ flips sign under exactly two of the four Pauli channels. Consequently $p_A^{(x)}(a,b) = \frac{1}{4}$ for all $a,b \in \{+1,-1\}$.

\emph{(ii).} Consider any realization $(\rho_\mu^{(x)},\E_{\sigma_\mu}) \in \mathcal{M}_x$ paired with $(\sigma,\F) = (\dyad{+}{+},\id_B)$, where $\sigma = \frac{1}{2}(\mathds{1}_B + \sigma_1)$. For the initial observable $\sigma_1$ and final observable $\sigma_2$ on $A$, we have $\frac{1}{2}\{\sigma_1,\rho_\mu^{(x)}\} = \frac{1}{2}\sigma_1$, so $\langle \sigma_1,\sigma_2 \rangle_A = \frac{1}{2}\mathrm{Tr}[\sigma_2\,\E_{\sigma_\mu}(\sigma_1)] = 0$. Meanwhile, using $[\sigma_1,\sigma_3] = -2i\sigma_2$ and $\E_{\sigma_\mu}(\sigma_2) = (-1)^\mu \sigma_2$ for all $\mu \in \{0,1,2,3\}$, the local linear-response function~\eqref{eq:linear-response} on $A$ evaluates to
\begin{align*}
&\operatorname{Im}\bigl(\mathcal{I}_A(\sigma_1,\sigma_2)\bigr) \\
&\quad = -\frac{i}{2}\,\mathrm{Tr}\bigl[\sigma_2\,\E_{\sigma_\mu}([\sigma_1,\rho_\mu^{(x)}])\bigr] \\
&\quad = -\frac{1}{2}(-1)^{x+2\mu}\mathrm{Tr}(\sigma_2^2) = -(-1)^x \, .
\end{align*}
Note that this value is independent of $\mu$, so averaging over $\mathcal{M}_x$ likewise gives $\operatorname{Im}(\mathcal{I}_A^{(x)}(\sigma_1,\sigma_2)) = -(-1)^x$. On qubit $B$, we have $\frac{1}{2}\{\sigma_3,\sigma\} = \frac{1}{2}\sigma_3$, hence $\langle \sigma_3,\sigma_2 \rangle_B = \frac{1}{2}\mathrm{Tr}(\sigma_2 \sigma_3) = 0$, while $[\sigma_3,\sigma_1] = 2i\sigma_2$ yields
\begin{align*}
\operatorname{Im}\bigl(\mathcal{I}_B(\sigma_3,\sigma_2)\bigr)
&= -\frac{i}{2}\,\mathrm{Tr}\bigl(\sigma_2\,[\sigma_3,\sigma]\bigr) \\
&= \frac{1}{2}\mathrm{Tr}(\sigma_2^2) = 1 \, .
\end{align*}
Substituting these values into Eq.~\eqref{eq:factorization-law} gives
\begin{align*}
&\langle \sigma_1 \otimes \sigma_3,\,\sigma_2 \otimes \sigma_2 \rangle_{AB} \\
&\quad = -\operatorname{Im}\bigl(\mathcal{I}_A(\sigma_1,\sigma_2)\bigr)\operatorname{Im}\bigl(\mathcal{I}_B(\sigma_3,\sigma_2)\bigr) \\
&\quad = (-1)^x \, .
\end{align*}
Because $\langle \sigma_1 \otimes \sigma_3,\,\sigma_2 \otimes \sigma_2 \rangle_{AB} \neq \langle \sigma_1,\sigma_2 \rangle_A \langle \sigma_3,\sigma_2 \rangle_B$, the reference dynamics $(\sigma,\F)$ is synchronized with every realization $(\rho_\mu^{(x)},\E_{\sigma_\mu}) \in \mathcal{M}_x$. Moreover, since $ab \in \{+1,-1\}$ has expectation value $(-1)^x$, we have $ab = (-1)^x$ with probability $1$ in every run.
\eprf

To compute the ensemble-averaged spacetime state $\Psi^{(x)}$ associated with $\mathcal{M}_x$, write the Jamio{\l}kowski operator of each Pauli channel in the Pauli basis as $\J(\E_{\sigma_\mu}) = \frac{1}{2}\sum_{\nu=0}^3 \sigma_\nu \otimes \E_{\sigma_\mu}(\sigma_\nu)$. By convex-linearity of spacetime states over ensembles of dynamics,
\begin{align*}
\Psi^{(x)}
&= \frac{1}{4}\sum_{\mu=0}^3 (\rho_\mu^{(x)} \otimes \mathds{1}_{A'})\,\J(\E_{\sigma_\mu}) \\
&= \frac{1}{16}\sum_{\nu=0}^3 \sigma_\nu \otimes \sum_{\mu=0}^3 \E_{\sigma_\mu}(\sigma_\nu) \\
&\quad + \frac{(-1)^x}{16}\sum_{\nu=0}^3 (\sigma_3 \sigma_\nu) \otimes \sum_{\mu=0}^3 (-1)^\mu \E_{\sigma_\mu}(\sigma_\nu) \, .
\end{align*}
In the first sum, $\sum_{\mu=0}^3 \E_{\sigma_\mu}(\sigma_\nu)$ equals $4\mathds{1}_{A'}$ for $\nu = 0$ and vanishes for $\nu \in \{1,2,3\}$. In the second sum, $\sum_{\mu=0}^3 (-1)^\mu \E_{\sigma_\mu}(\sigma_\nu)$ equals $4\sigma_2$ for $\nu = 2$ and vanishes for $\nu \in \{0,1,3\}$. Using $\sigma_3 \sigma_2 = -i\sigma_1$, we obtain
\[
\Psi^{(x)} = \frac{1}{4}\mathds{1}_A \otimes \mathds{1}_{A'} - \frac{i}{4}(-1)^x (\sigma_1 \otimes \sigma_2) \, ,
\]
whose Hermitian and anti-Hermitian parts are $\Psi_H^{(x)} = \frac{1}{4}\mathds{1}_A \otimes \mathds{1}_{A'}$ and $\Psi_{\bar{H}}^{(x)} = -\frac{i}{4}(-1)^x (\sigma_1 \otimes \sigma_2)$, respectively.

\subsection{Single-qubit L\"uders decoding bound}\label{app:single-qubit-bound}

Working still with the ensemble $\mathcal{M}_x$ of Proposition~\ref{prop:comm-protocol}, suppose Charlie attempts to guess a uniformly random bit $x$ on $A$ alone by performing an arbitrary initial L\"uders measurement with POVM effects $\{F_r\}$, followed by an adaptive final measurement and classical guessing rule. The initial measurement corresponds to positive semidefinite Kraus operators $K_r = \sqrt{F_r}$ satisfying $\sum_r K_r^2 = \mathds{1}_A$. Because the channel index $\mu \in \{0,1,2,3\}$ is sampled uniformly at random and hidden from Charlie, the unnormalized post-channel state conditioned on Alice's bit $x$ and Charlie's initial outcome $r$ is
\begin{align*}
&\omega_r^{(x)} = \frac{1}{4}\sum_{\mu=0}^3 \E_{\sigma_\mu}\bigl(K_r \rho_\mu^{(x)} K_r\bigr) \\
&\quad = \frac{1}{2}\biggl(\frac{1}{4}\sum_{\mu=0}^3 \E_{\sigma_\mu}(K_r^2)\biggr) \\
&\qquad + \frac{(-1)^x}{2}\biggl(\frac{1}{4}\sum_{\mu=0}^3 (-1)^\mu \E_{\sigma_\mu}(K_r \sigma_3 K_r)\biggr) \, ,
\end{align*}
where we substituted $\rho_\mu^{(x)} = \frac{1}{2}\bigl(\mathds{1}_A + (-1)^{x+\mu}\sigma_3\bigr)$. The factor $(-1)^\mu$ inherited from the encoding accounts for the signed channel average appearing in the second term.

To evaluate both averages, expand an arbitrary linear operator $T \in \L(\H_A)$ in the Pauli basis as $T = \frac{1}{2}\bigl(\mathrm{Tr}(T)\mathds{1}_A + \sum_{j=1}^3 \mathrm{Tr}(\sigma_j T)\sigma_j\bigr)$. Since $\E_{\sigma_\mu}(\mathds{1}_A) = \mathds{1}_{A'}$ while each traceless Pauli matrix $\sigma_j$ flips sign under exactly two of the four Pauli channels, the ordinary average is completely depolarizing,
\[
\frac{1}{4}\sum_{\mu=0}^3 \E_{\sigma_\mu}(T) = \frac{1}{2}\mathrm{Tr}(T)\mathds{1}_{A'} \, .
\]
For the signed average, note that $\E_{\sigma_\mu}(\sigma_2) = (-1)^\mu \sigma_2$ for every $\mu \in \{0,1,2,3\}$, so $(-1)^\mu \E_{\sigma_\mu}(\sigma_2) = \sigma_2$ for all $\mu$. By contrast, for each of $\mathds{1}_A$, $\sigma_1$, and $\sigma_3$, the signed images under $\{\E_{\sigma_\mu}\}$ contain two $+1$ and two $-1$ entries and therefore sum to zero. Only the $\sigma_2$-component survives, yielding
\[
\frac{1}{4}\sum_{\mu=0}^3 (-1)^\mu \E_{\sigma_\mu}(T) = \frac{1}{2}\mathrm{Tr}(\sigma_2 T)\sigma_2 \, .
\]

Now write each positive semidefinite Kraus operator in the Pauli basis as $K_r = u_r \mathds{1}_A + \vec{v}_r \cdot \vec{\sigma}$, where $u_r \in \mathbb{R}$ and $\vec{v}_r = (v_{r,1}, v_{r,2}, v_{r,3}) \in \mathbb{R}^3$ satisfy $\|\vec{v}_r\| \le u_r$. Using the identity $(\vec{v}_r \cdot \vec{\sigma})\sigma_3(\vec{v}_r \cdot \vec{\sigma}) = 2v_{r,3}(\vec{v}_r \cdot \vec{\sigma}) - \|\vec{v}_r\|^2 \sigma_3$, we expand
\begin{align*}
K_r \sigma_3 K_r
&= (u_r^2 - \|\vec{v}_r\|^2)\sigma_3 + 2u_r v_{r,3}\mathds{1}_A \\
&\quad + 2v_{r,3}(\vec{v}_r \cdot \vec{\sigma}) \, ,
\end{align*}
from which $\mathrm{Tr}(\sigma_2 K_r \sigma_3 K_r) = 4 v_{r,2} v_{r,3}$. Applying the two channel averages above to $\omega_r^{(x)}$, with $T = K_r^2$ in the first term and $T = K_r \sigma_3 K_r$ in the second, gives
\[
\omega_r^{(x)} = \frac{1}{4}\mathrm{Tr}(K_r^2)\mathds{1}_{A'} + (-1)^x v_{r,2} v_{r,3}\,\sigma_2 \, .
\]

For a uniformly random bit $x$, any adaptive final measurement and classical guessing rule conditioned on $r$ reduces to a two-outcome POVM $\{M_{0|r}, M_{1|r}\}$ on $A'$ (with $M_{0|r} + M_{1|r} = \mathds{1}_{A'}$), where $M_{x|r}$ corresponds to guessing $x$. The guessing probability then satisfies
\begin{align*}
p_{\mathrm{succ}}
&= \frac{1}{2}\sum_r \mathrm{Tr}\bigl(M_{0|r}\,\omega_r^{(0)} + M_{1|r}\,\omega_r^{(1)}\bigr) \\
&= \frac{1}{2} + \frac{1}{2}\sum_r v_{r,2}v_{r,3} \\
&\qquad \times \mathrm{Tr}\bigl[(M_{0|r} - M_{1|r})\sigma_2\bigr] \, ,
\end{align*}
where we used $\mathrm{Tr}(M_{0|r} + M_{1|r}) = 2$ and $\sum_r \mathrm{Tr}(K_r^2) = \mathrm{Tr}(\mathds{1}_A) = 2$. Because $-\mathds{1}_{A'} \le M_{0|r} - M_{1|r} \le \mathds{1}_{A'}$, we have $|\mathrm{Tr}[(M_{0|r} - M_{1|r})\sigma_2]| \le \|\sigma_2\|_1 = 2$ for each $r$. Equality is attained by measuring $\sigma_2$ at the final time and guessing $x = 0$ when the product of $\mathrm{sgn}(v_{r,2}v_{r,3})$ and the outcome is $+1$ and $x = 1$ when it is $-1$ (with any guess when $v_{r,2}v_{r,3} = 0$), which yields the optimal guessing probability
\[
p_{\mathrm{succ}} = \frac{1}{2} + \sum_r |v_{r,2}v_{r,3}| \, .
\]
Finally, since $2|v_{r,2}v_{r,3}| \le v_{r,2}^2 + v_{r,3}^2 \le \|\vec{v}_r\|^2 \le u_r^2$, we obtain $\mathrm{Tr}(K_r^2) = 2(u_r^2 + \|\vec{v}_r\|^2) \ge 4\|\vec{v}_r\|^2 \ge 8|v_{r,2}v_{r,3}|$. Summing $|v_{r,2}v_{r,3}| \le \frac{1}{8}\mathrm{Tr}(K_r^2)$ over $r$ yields
\[
p_{\mathrm{succ}} \le \frac{1}{2} + \frac{1}{8}\sum_r \mathrm{Tr}(K_r^2) = \frac{3}{4} \, .
\]
This bound is attained by measuring $(\sigma_2 + \sigma_3)/\sqrt{2}$ initially, whose projectors $K_\pm = \frac{1}{2}\bigl(\mathds{1}_A \pm (\sigma_2 + \sigma_3)/\sqrt{2}\bigr)$ satisfy $v_{\pm,2} = v_{\pm,3} = \pm 1/(2\sqrt{2})$ and thus $v_{\pm,2}v_{\pm,3} = +1/8$ for both outcomes. Consequently, Charlie reaches $p_{\mathrm{succ}} = \frac{1}{2} + \frac{1}{8} + \frac{1}{8} = \frac{3}{4}$ simply by measuring $\sigma_2$ at the final time and guessing $x = 0$ for outcome $+1$ and $x = 1$ for outcome $-1$.

\section{Proof of Theorem~\ref{thm:semi-classical-compat}}\label{app:semi-classical-proof}

\bprf
\emph{(i) $\Leftrightarrow$ (ii).} Choose an orthonormal eigenbasis $\{\ket{i}\}_{i=1}^{d_A}$ of $\rho$ adapted to the eigenprojectors $\{\Pi_k\}_{k=1}^r$, so that $\rho = \sum_{i=1}^{d_A} \mu_i \dyad{i}{i}$ with $\mu_i \in \{\lambda_1,\dots,\lambda_r\}$. Using $\J(\E) = \sum_{i,j=1}^{d_A} \dyad{i}{j} \otimes \E(\dyad{j}{i})$, we obtain
\begin{align*}
&\bigl[\rho \otimes \mathds{1}_{A'},\,\J(\E)\bigr] \\
&\qquad = \sum_{i,j=1}^{d_A} (\mu_i - \mu_j)\,\dyad{i}{j} \otimes \E(\dyad{j}{i}) \, .
\end{align*}
Since the operators $\{\dyad{i}{j}\}_{i,j=1}^{d_A}$ form a basis of $\L(\H_A)$, this commutator vanishes if and only if $(\mu_i - \mu_j)\,\E(\dyad{j}{i}) = 0$ for all $i,j \in \{1,\dots,d_A\}$, or equivalently $\E(\dyad{j}{i}) = 0$ whenever $\mu_i \neq \mu_j$. On the other hand, for any $X = \sum_{i,j=1}^{d_A} X_{ji}\dyad{j}{i} \in \L(\H_A)$, the pinching channel removes precisely the off-diagonal terms between distinct eigenspaces, giving $\mathcal{P}_\rho(X) = \sum_{\mu_i = \mu_j} X_{ji}\dyad{j}{i}$ and hence
\[
\E(X) - (\E \circ \mathcal{P}_\rho)(X) = \sum_{\mu_i \neq \mu_j} X_{ji}\,\E(\dyad{j}{i}) \, .
\]
Consequently, $\E = \E \circ \mathcal{P}_\rho$ holds if and only if $\E(\dyad{j}{i}) = 0$ whenever $\mu_i \neq \mu_j$, proving the equivalence of~(i) and~(ii).

\emph{(ii) $\Rightarrow$ (iii).} Suppose that $\E = \E \circ \mathcal{P}_\rho$, and define $\mathcal{I}_k : \L(\H_A) \to \L(\H_{A'})$ by $\mathcal{I}_k(X) = \E(\Pi_k X \Pi_k)$ for each $k \in \{1,\dots,r\}$. Each $\mathcal{I}_k$ is completely positive as the composition of two completely positive maps, and summing over $k$ yields $\sum_{k=1}^r \mathcal{I}_k = \E \circ \mathcal{P}_\rho = \E$. Moreover, trace preservation of $\E$, cyclicity of the trace, and $\Pi_k^2 = \Pi_k$ give
\[
\mathrm{Tr}\bigl[\mathcal{I}_k(X)\bigr] = \mathrm{Tr}[\Pi_k X \Pi_k] = \mathrm{Tr}[\Pi_k X]
\]
for all $X \in \L(\H_A)$. Thus $\{\mathcal{I}_k\}_{k=1}^r$ is a quantum instrument showing that $\mathsf{P}_\rho$ is compatible with $\E$.

\emph{(iii) $\Rightarrow$ (ii).} Suppose that $\mathsf{P}_\rho$ is compatible with $\E$, and let $\{\mathcal{I}_k\}_{k=1}^r$ be a compatible quantum instrument with Kraus representations $\mathcal{I}_k(X) = \sum_m K_{k,m} X K_{k,m}^{\dag}$. The marginal condition $\mathrm{Tr}[\mathcal{I}_k(X)] = \mathrm{Tr}[\Pi_k X]$ for all $X \in \L(\H_A)$ is equivalent to
\[
\sum_m K_{k,m}^{\dag} K_{k,m} = \Pi_k \, .
\]
Setting $\Pi_k^{\perp} = \mathds{1}_A - \Pi_k$ and multiplying on both sides by $\Pi_k^{\perp}$ yields
\[
\sum_m \bigl(K_{k,m}\Pi_k^{\perp}\bigr)^{\dag}\bigl(K_{k,m}\Pi_k^{\perp}\bigr) = \Pi_k^{\perp}\Pi_k\Pi_k^{\perp} = 0 \, .
\]
Since each term in the sum is positive semidefinite, every summand vanishes individually, so $K_{k,m}\Pi_k^{\perp} = 0$ and hence $K_{k,m} = K_{k,m}\Pi_k$ for all $k$ and $m$. It follows that $\mathcal{I}_k(X) = \mathcal{I}_k(\Pi_k X \Pi_k)$ for all $X \in \L(\H_A)$. Using $\E = \sum_{k=1}^r \mathcal{I}_k$ and the orthogonality relations $\Pi_k \Pi_l = \delta_{kl}\Pi_k$, we obtain for every $X \in \L(\H_A)$,
\begin{align*}
(\E \circ \mathcal{P}_\rho)(X)
&= \sum_{k=1}^r \mathcal{I}_k\bigl(\Pi_k \mathcal{P}_\rho(X) \Pi_k\bigr) \\
&= \sum_{k,l=1}^r \mathcal{I}_k(\Pi_k \Pi_l X \Pi_l \Pi_k) \\
&= \sum_{k=1}^r \mathcal{I}_k(\Pi_k X \Pi_k) = \sum_{k=1}^r \mathcal{I}_k(X) = \E(X) \, ,
\end{align*}
which establishes Eq.~\eqref{eq:pinching-inv}.

\emph{(i) $\Leftrightarrow$ (iv).} If $[\rho \otimes \mathds{1}_{A'},\,\J(\E)] = 0$, then Theorem~\ref{thm:sync-commutator} implies that $(\rho,\E)$ is unsynchronized with every dynamics $(\sigma,\F) \in \D(B,B')$. Conversely, if $[\rho \otimes \mathds{1}_{A'},\,\J(\E)] \neq 0$, then Theorem~\ref{thm:sync-commutator} shows that $(\rho,\E)$ synchronizes with itself (taking $(\sigma,\F) = (\rho,\E)$), violating~(iv).
\eprf

\section{Proof of Theorem~\ref{thm:retrodiction-game}}\label{app:retrodiction-proof}

\bprf
Fix $k,l \in \{1,2,3\}$ and let $p_{AB}^{(x)}(a,b)$ denote the ensemble-averaged joint probability of observing parity outcomes $(a,b) \in \{+1,-1\}^2$ given Alice's bit $x \in \{0,1\}$. As a binary distribution on $\{+1,-1\}^2$, $p_{AB}^{(x)}(a,b)$ is completely determined by its marginal expectations $\langle a \rangle_{AB}^{(x)}$, $\langle b \rangle_{AB}^{(x)}$ and product expectation $\langle ab \rangle_{AB}^{(x)} = \langle \sigma_1 \otimes \sigma_k,\,\sigma_2 \otimes \sigma_l \rangle_{AB}^{(x)}$.

By Proposition~\ref{prop:comm-protocol}(i), the ensemble-averaged initial state on $A$ is $\frac{1}{2}\mathds{1}_A$, so the initial marginal vanishes,
\[
\langle a \rangle_{AB}^{(x)} = \mathrm{Tr}\bigl[(\sigma_1 \otimes \sigma_k)(\tfrac{1}{2}\mathds{1}_A \otimes \sigma)\bigr] = 0 \, .
\]
For the final marginal, the non-selective L\"uders parity map $\mathcal{P}_{1k}(\tau) = \frac{1}{2}\bigl(\tau + (\sigma_1 \otimes \sigma_k)\tau(\sigma_1 \otimes \sigma_k)\bigr)$ acts on $\rho_\mu^{(x)} \otimes \sigma$ via $\sigma_1 \sigma_3 \sigma_1 = -\sigma_3$ to give
\begin{align*}
\mathcal{P}_{1k}(\rho_\mu^{(x)} \otimes \sigma)
&= \frac{1}{2}\mathds{1}_A \otimes \mathcal{P}_k(\sigma) \\
&\quad + \frac{1}{4}(-1)^{x+\mu}\sigma_3 \otimes (\sigma - \sigma_k \sigma \sigma_k) \, .
\end{align*}
Applying $\E_{\sigma_\mu} \otimes \F$ and averaging over $\mu \in \{0,1,2,3\}$ eliminates the second term since $\sum_{\mu=0}^3 (-1)^{x+\mu}\E_{\sigma_\mu}(\sigma_3) = 0$, leaving $\frac{1}{2}\mathds{1}_{A'} \otimes \F(\mathcal{P}_k(\sigma))$. Tracing against $\sigma_2 \otimes \sigma_l$ therefore yields $\langle b \rangle_{AB}^{(x)} = 0$.

For the product expectation, averaging Eq.~\eqref{eq:factorization-law} over Alice's ensemble $\mathcal{M}_x$ and using $\langle \sigma_1,\sigma_2 \rangle_A^{(x)} = 0$ and $\operatorname{Im}(\mathcal{I}_A^{(x)}(\sigma_1,\sigma_2)) = -(-1)^x$ (from Appendix~\ref{app:comm-proof}) gives
\[
\langle \sigma_1 \otimes \sigma_k,\,\sigma_2 \otimes \sigma_l \rangle_{AB}^{(x)} = (-1)^x \operatorname{Im}\bigl(\mathcal{I}_B(\sigma_k,\sigma_l)\bigr) \, .
\]
Combining the three moments yields the joint outcome distribution
\[
p_{AB}^{(x)}(a,b) = \frac{1}{4}\Bigl(1 + ab\,(-1)^x \operatorname{Im}\bigl(\mathcal{I}_B(\sigma_k,\sigma_l)\bigr)\Bigr) \, .
\]
Since $x$ is uniformly distributed, the Bayes-optimal guessing probability for fixed $(k,l)$ is achieved by maximum-likelihood decoding of $(a,b)$ and equals
\begin{align*}
p_{\mathrm{succ}}(k,l)
&= \frac{1}{2}\sum_{a,b \in \{\pm 1\}} \max\bigl\{p_{AB}^{(0)}(a,b),\,p_{AB}^{(1)}(a,b)\bigr\} \\
&= \frac{1}{2}\Bigl(1 + \bigl|\operatorname{Im}\bigl(\mathcal{I}_B(\sigma_k,\sigma_l)\bigr)\bigr|\Bigr) \, ,
\end{align*}
attained by outputting $\hat{x} = 0$ when $ab\,\operatorname{sgn}\bigl(\operatorname{Im}(\mathcal{I}_B(\sigma_k,\sigma_l))\bigr) = +1$ and $\hat{x} = 1$ otherwise. Maximizing over $k,l \in \{1,2,3\}$ establishes Eq.~\eqref{eq:optimal-succ}. Finally, by Eq.~\eqref{eq:single-qubit-commutator}, the maximum in Eq.~\eqref{eq:optimal-succ} is nonzero if and only if $[\sigma \otimes \mathds{1}_{B'},\,\J(\F)] \neq 0$.
\eprf

\section{Proof of Proposition~\ref{prop:pm-decoding}}\label{app:pm-decoding-proof}

\bprf
We first determine the minimum contextual fraction $\min_{\tau \in \S(AB)} \mathrm{CF}(e_\tau)$ under the fixed-time ordering~\eqref{eq-pm-order} with the channel $\mathcal{G}$ acting on $A$ during the second interval and the aligned final readout $\tilde{\nu} = (U^{\dag}\sigma_2 U) \otimes \sigma_2$ replacing $\nu$. In the four mixed contexts of Eq.~\eqref{eq-pm-order}, the final measurement acts on $B$ alone, leaving all four context products equal to $+1$ and all single-observable marginals unaffected by $\mathcal{G}$.

In the third row $(\lambda,\mu,\tilde{\nu})$ and third column $(N,n,\tilde{\nu})$, the first interval is noiseless, so observing outcomes $(a,b) \in \{+1,-1\}^2$ for the first two commuting parity observables prepares a maximally entangled joint eigenstate $\dyad{\psi_{a,b}}{\psi_{a,b}}$ with $\nu$-eigenvalue $sab$, where $s = +1$ in the third row and $s = -1$ in the third column. Among the four operators $\sigma_j \otimes \sigma_2$ ($j \in \{0,1,2,3\}$), each operator with $j \neq 2$ anticommutes with at least one of the first two observables in both global contexts and therefore has vanishing expectation value in $\dyad{\psi_{a,b}}{\psi_{a,b}}$. Expanding $\mathcal{G}^{\dag}(U^{\dag}\sigma_2 U)$ in the Pauli basis, the coefficient of $\sigma_2$ is
\begin{align*}
\frac{1}{2}\mathrm{Tr}\bigl[\sigma_2\,\mathcal{G}^{\dag}(U^{\dag}\sigma_2 U)\bigr]
&= \frac{1}{2}\mathrm{Tr}\bigl[\sigma_2\,U\mathcal{G}(\sigma_2)U^{\dag}\bigr] \\
&= \frac{1}{2}\mathrm{Tr}(d\,\sigma_2^2) = d \, .
\end{align*}
Hence the final outcome $c \in \{+1,-1\}$ of $\tilde{\nu}$ satisfies
\begin{align*}
\mathbb{E}[c \mid a,b]
&= \mathrm{Tr}\Bigl[\bigl(\mathcal{G}^{\dag}(U^{\dag}\sigma_2 U) \otimes \sigma_2\bigr)\dyad{\psi_{a,b}}{\psi_{a,b}}\Bigr] \\
&= d\,\mathrm{Tr}\bigl[\nu\dyad{\psi_{a,b}}{\psi_{a,b}}\bigr] = sab\,d \, .
\end{align*}
Summing over $(a,b)$ shows that $\tilde{\nu}$ has marginal expectation value $d\,\mathrm{Tr}(\nu\tau)$ in both global contexts while the other eight single-observable marginals remain unchanged, confirming that $e_\tau$ satisfies no-disturbance. Furthermore, $\langle \lambda\mu\tilde{\nu} \rangle = d$ and $\langle Nn\tilde{\nu} \rangle = -d$, yielding $\langle \mathrm{PM} \rangle_{e_\tau} = 4 + 2d$ for every $\tau \in \S(AB)$. For any convex decomposition $e_\tau = q\,e^{\mathrm{NC}} + (1 - q)\,e'$, the noncontextual bound $\langle \mathrm{PM} \rangle_{e^{\mathrm{NC}}} \le 4$ and the algebraic maximum $\langle \mathrm{PM} \rangle_{e'} \le 6$ imply
\[
4 + 2d = \langle \mathrm{PM} \rangle_{e_\tau} \le 4q + 6(1 - q) = 6 - 2q \, ,
\]
so $q \le 1 - d$ and consequently $\mathrm{CF}(e_\tau) = 1 - q_{\max} \ge d$ for every $\tau \in \S(AB)$.

To see that the lower bound is attained at $\tau = \frac{1}{4}\mathds{1}_{AB}$, note that on the maximally mixed input all single-time and two-time marginals vanish in every context, so each context has distribution $p(a,b,c) = \frac{1}{8}(1 + abc\,t)$, with $t = 1$ in the four mixed contexts and $t = d, -d$ in the third row and column, respectively. At $d = 0$, these six distributions are reproduced by a noncontextual model that assigns independent uniform signs in $\{+1,-1\}$ to $L, M, l, m, \tilde{\nu}$ and sets $N = LM$, $n = lm$, $\lambda = Ll$, and $\mu = Mm$. For arbitrary $d \in [0,1]$, the empirical model $e_{\mathds{1}/4}$ is the convex mixture of the $d = 0$ and $d = 1$ models with weights $1 - d$ and $d$, establishing $\mathrm{CF}(e_{\mathds{1}/4}) = d$ and hence $\min_{\tau \in \S(AB)}\mathrm{CF}(e_\tau) = d$.

Finally, we evaluate $p_{\mathrm{loc}}$ and $p_{\mathrm{par}}$ in the decoding protocol of Proposition~\ref{prop:comm-protocol} when $\mathcal{G}$ acts on $A$ after $\E_{\sigma_\mu}$. For an arbitrary initial single-qubit L\"uders measurement $\{K_r\}$ on $A$ alone, applying $\mathcal{G}$ to the post-channel states $\omega_r^{(x)}$ derived in Appendix~\ref{app:single-qubit-bound} gives
\[
\mathcal{G}\bigl(\omega_r^{(0)} - \omega_r^{(1)}\bigr) = 2v_{r,2}v_{r,3}\,\mathcal{G}(\sigma_2) \, .
\]
Repeating the optimization over final two-outcome POVMs $\{M_{0|r}, M_{1|r}\}$ from Appendix~\ref{app:single-qubit-bound} replaces $\|\sigma_2\|_1 = 2$ by $\|\mathcal{G}(\sigma_2)\|_1 = 2d$, yielding
\[
p_{\mathrm{loc}} = \frac{1}{2} + d \sum_r |v_{r,2}v_{r,3}| \le \frac{1}{2} + \frac{d}{4} \, ,
\]
with equality attained by the same initial measurement $(\sigma_2 + \sigma_3)/\sqrt{2}$ followed by measuring $U^{\dag}\sigma_2 U$.

For Charlie's initial parity measurement of $\sigma_1 \otimes \sigma_3$ on $\rho_\mu^{(x)} \otimes \dyad{+}{+}$, let $a \in \{+1,-1\}$ denote the parity outcome, which occurs with probability $1/2$ for every $x$ and $\mu$. Prior to Alice's Pauli channel, the two commuting observables $\sigma_1 \otimes \sigma_3$ and $\sigma_3 \otimes \sigma_1$ take definite values $a$ and $(-1)^{x+\mu}$, respectively, so the normalized post-measurement state is
\begin{align*}
&\frac{1}{4}\bigl(\mathds{1}_{AB} + a\,\sigma_1 \otimes \sigma_3 + (-1)^{x+\mu}\sigma_3 \otimes \sigma_1 \\
&\qquad + a(-1)^{x+\mu}\sigma_2 \otimes \sigma_2\bigr) \, .
\end{align*}
Applying $\E_{\sigma_\mu} \otimes \id_B$ and averaging uniformly over $\mu \in \{0,1,2,3\}$ annihilates the $\sigma_1 \otimes \sigma_3$ and $\sigma_3 \otimes \sigma_1$ terms while leaving $(-1)^\mu \E_{\sigma_\mu}(\sigma_2) = \sigma_2$ invariant, yielding the state $\omega_{a(-1)^x}$, where we set $\omega_h = \frac{1}{4}\bigl(\mathds{1}_{AB} + h\,\sigma_2 \otimes \sigma_2\bigr)$ for $h \in \{+1,-1\}$. After $\mathcal{G} \otimes \id_B$, the two states corresponding to $x = 0$ and $x = 1$ have trace distance
\[
\frac{1}{2}\bigl\|(\mathcal{G} \otimes \id_B)(\omega_+ - \omega_-)\bigr\|_1
= \frac{1}{4}\bigl\|\mathcal{G}(\sigma_2) \otimes \sigma_2\bigr\|_1 = d \, .
\]
By Helstrom's bound, Charlie's optimal guessing probability is $p_{\mathrm{par}} = \frac{1}{2}(1 + d)$, attained by measuring $\tilde{\nu} = (U^{\dag}\sigma_2 U) \otimes \sigma_2$. Combining the expressions for $p_{\mathrm{par}}$ and $p_{\mathrm{loc}}$ gives $4(p_{\mathrm{par}} - p_{\mathrm{loc}}) = d$, establishing Eq.~\eqref{eq-pm-gain}.
\eprf

\bibliography{references}

\end{document}